\documentclass[11pt]{article}
\usepackage[a4paper,margin=23mm]{geometry}
\usepackage[T1]{fontenc}
\usepackage{lmodern,microtype}
\usepackage{amsmath,amssymb,amsthm,mathtools}
\usepackage{enumitem,booktabs,array,needspace}
\newcolumntype{L}[1]{>{\raggedright\arraybackslash}p{#1}}
\usepackage{hyperref}
\hypersetup{
  pdftitle={Step Recursion: Exact Oracle Degrees, Clock Capacity and Adaptive Query Lower Bounds},
  pdfauthor={Kirill Osipov},
  pdfsubject={Exact oracle degrees, accessible clock capacity, randomized separations, and adaptive threshold query lower bounds},
  pdfkeywords={step recursion, oracle complexity, clock capacity, branching programs, query lower bounds, majority, randomization, computability}
}
\usepackage{xcolor}
\hypersetup{colorlinks=true,linkcolor=blue!50!black,citecolor=blue!50!black,urlcolor=blue!50!black}
\newtheorem{theorem}{Theorem}[section]
\newtheorem{lemma}[theorem]{Lemma}
\newtheorem{proposition}[theorem]{Proposition}
\newtheorem{corollary}[theorem]{Corollary}
\newtheorem{remark}[theorem]{Remark}
\theoremstyle{definition}
\newtheorem{definition}[theorem]{Definition}
\theoremstyle{remark}
\newcommand{\NN}{\mathbb N}
\newcommand{\Alg}{\mathcal A_\rho(B_0)}
\newcommand{\depth}{D_\rho}
\newcommand{\SR}{\operatorname{SR}_\rho}
\newcommand{\one}[1]{\mathbf 1\{#1\}}
\newcommand{\can}{\operatorname{Can}}
\newcommand{\lift}{\operatorname{Lift}}
\newcommand{\add}{\operatorname{Add}}
\newcommand{\mul}{\operatorname{Mul}}
\newcommand{\eqd}{\operatorname{Eq}_D}
\newcommand{\ged}{\operatorname{Ge}_D}
\newcommand{\gtd}{\operatorname{Gt}_D}
\newcommand{\rd}{\operatorname R}
\title{Step Recursion: Exact Oracle Degrees, Clock Capacity and Adaptive Query Lower Bounds}
\author{Kirill Osipov\thanks{The Hague, The Netherlands. Correspondence: \texttt{d503@acmer.me}.}}
\date{9 December 2026}
\begin{document}
\maketitle

\begin{abstract}
We establish an exact resource characterization for bounded step recursion along arbitrary strict descents: the minimum deterministic oracle-sensitive degree of each block of a uniformly source-definable symmetric Boolean aggregation equals its dependent orbit-cover rank, clock-tree capacity and single-clock growth rank. For grid dimension $k$ and a nonempty active budget set, this is the least $e$ for which $D_\rho(B)^k=O(D_\rho(C(B))^e)$ on that set, with a legal oracle-free unary clock $C$ satisfying $D_\rho(C(B))\ge D_\rho(B)$. Nonadaptive sources attain all block minima simultaneously. Thus dependent clock and address-map optimization reduces to accessible unary-clock growth.

Polynomial-time computable descents realize every positive deterministic--randomized degree pair $(a,b)$ with $1\le b\le a\le k$. Even identical depth maps, active orbits and full maximum-depth reach profiles do not determine either degree. Probabilistic clock capacities bracket bounded-error randomized degree and characterize degree at most one exactly. At fixed symmetric degree spectra and common reach data, arbitrary Turing degrees coexist with pairwise incomparable recursion algebras. For predecessor descent, source admissibility and equivalence of legal unary oracle-free Boolean sources are $\Pi^0_1$-complete, and testing whether the minimum deterministic or bounded-error randomized degree is at most a fixed $0\le d<k$ is $\Sigma^0_2$-complete. A scalar compiler connects the model to classical space complexity and characterizes degree-at-most-one transcript laws at a fixed space scale by boundedly many announced query blocks; exact first-one stopping at unbounded lengths requires degree two.

Independently of the recursion formalism, we prove a quantitative query penalty for early width restrictions in exact majority: every deterministic adaptive branching program on $N\ge4$ bits with width at most $W$ through layer $\lfloor N/4\rfloor$ requires at least $N+\lfloor N/(8W)\rfloor$ queries in the worst case, with unrestricted later width. In particular, the overhead is $\Omega(N/W)$ for $W=o(N)$. A scalar-interface extension yields $B^k+\Omega_F(B^{k-1})$ queries for every fixed legal exact predecessor source $F$ computing majority on $k$-dimensional grids, $k\ge2$.
\end{abstract}

\noindent\textbf{Keywords:} step recursion, oracle complexity, clock capacity, branching programs,
query lower bounds, majority, randomized computation, computability.\par
\noindent\textbf{2020 MSC:} Primary 03D20. Secondary 03D15, 03D30, 03C13, 68Q15.\par

\section{Introduction}\label{sec:intro}
Throughout, $\mathbb N=\{0,1,2,\ldots\}$. A strict descent is a map $\rho:\mathbb N\to\mathbb N$ with $\rho(0)=0$ and $\rho(y)<y$ for $y>0$. We study the algebra $\mathcal A_\rho(B_0)$ generated by zero, successor and projections under composition and one-state step recursion with earlier all-input majorants. The depth $D_\rho(B)$ is the number of descent steps from budget $B$ to zero. Each depth $0,\ldots,D_\rho(B)$ occurs once on its orbit, but addresses need not equal depths.

For a Boolean oracle $P$ of arity $k+1$ ($k\ge1$), write $N_k^P(B)$ for its number of true entries on the canonical grid of $D_\rho(B)^k$ tuples. A budget-indexed symmetric aggregation depends on the oracle only through this count. We ask which such functions are definable and what minimum oracle-sensitive source degree they require. The degree charges oracle-dependent folds, not oracle-free computation, total time, or numerical workspace. We use integer intervals, $\mathbf1\{E\}$ for truth values, $v_p(n)$ for prime valuations, and DAG for directed acyclic graph.

\paragraph{Main characterization.} For independent Boolean oracle blocks of arities $k_i+1$, let $A_i$ be the budgets at which varying count $i$ alone can change a uniformly source-definable symmetric aggregation. Write $d_i$ for the least source degree charged to that block. For $A_i\ne\varnothing$, the main theorem (Theorems~\ref{thm:budget-exact}, \ref{thm:clock-capacity} and~\ref{thm:unary-clock}) is
\[
 \begin{gathered}
 d_i=\kappa_{\rho,k_i}(A_i)=\lambda_{\rho,k_i}(A_i)\\
 =\min\left\{e\in\{0,\ldots,k_i\}:\begin{array}{l}
 \exists C,K\ \forall B\in A_i,\\
 D_\rho(B)^{k_i}\le K D_\rho(C(B))^e,\\
 D_\rho(C(B))\ge D_\rho(B)
 \end{array}\right\}.
 \end{gathered}
\]
Here $C$ is an oracle-free legal unary source and $K$ a positive integer. An empty active set has degree $-\infty$. The rank $\kappa$ requires address maps and $\lambda$ only enough leaves. Nonadaptive sources attain all minima, active sets are definable, and certificates normalize to oracle-free bounds (Corollary~\ref{cor:majorant-normal}).

\paragraph{Accessibility and randomization.} Theorems~\ref{thm:same-depth-spectrum}, \ref{thm:random-gap}, \ref{thm:reach-profile-gap} separate degrees under increasingly strong common-depth constraints; Theorems~\ref{thm:prob-sandwich}, \ref{thm:random-degree-one} characterize the degree-one randomized case. For nondecreasing $D_\rho$ (in particular nondecreasing $\rho$), $H(B)=\max_{x\le B}D_\rho(x)=D_\rho(B)$, and both minima are $k$ on unbounded active depths, zero on bounded nonempty activity, $-\infty$ on empty activity. Intermediate degrees and strict randomization gaps thus require nonmonotone depths.

\paragraph{Adaptive query overhead.} Theorem~\ref{thm:threshold-bp} is independent of the source grammar: exact majority on $N$ bits requires $N+\lfloor N/(8W)\rfloor$ actual queries in the worst case if the width is at most $W$ through layer $\lfloor N/4\rfloor$, even if the remaining width is unbounded. Theorem~\ref{thm:scalar-threshold-overhead} uses the scalar return interface directly, giving $B^k+\Omega_F(B^{k-1})$ grid queries for a fixed exact predecessor source. The latter is not obtained by identifying a scalar alphabet with the width of the entire evaluator. Both bounds concern exact deterministic computation.

\paragraph{Computability and machine models.} Theorems~\ref{thm:turing-antichain}--\ref{thm:query-normal-form} connect these invariants to relative computability, minimization, machine space and adaptive query transcripts.

\paragraph{Relation to previous work.} Predecessor recursion is related to low Grzegorczyk classes \cite{Kuty87,BellNiggl}, bounded counting and argument-bounded algebras \cite{Kuty1988,Barra2010}. Safe recursion and second-order feasibility control distinct resources \cite{BellantoniCook1992,KapronCook1996}; relativized small classes are studied in \cite{AehligCookNguyen2016}. Classical symmetric decision-tree bounds and consecutive-integer LCM inequalities \cite{Wegener1984,BuhrmanDeWolf2002,FarhiKane2009} are ingredients. The author's preprints \cite{Osipov2026a,Osipov2026c} concern generalized-inverse hierarchies and qualitative equal-depth separation. They are cited solely for attribution: the present proofs are self-contained and depend on no unpublished results. Classical small-space characterizations \cite{Jones1999,Kristiansen2005} and undecidable subrecursive equivalence \cite{ConstableMuchnick1972} provide context for the machine and minimization results. No standard complexity-class separation is claimed.

\section{The minimal-basis step-recursion algebra}\label{sec:model}
\begin{definition}[Descent and source algebra]\label{def:algebra}
Fix an arbitrary $\rho:\NN\to\NN$ satisfying $\rho(0)=0$ and
$\rho(y)<y$ for $y>0$.  Define iteration by
$\rho^{[0]}(y)=y$ and
$\rho^{[j+1]}(y)=\rho(\rho^{[j]}(y))$. Iteration is not an extra source constructor.  Put
\[
\depth(y)=\min\{k\in\NN:\rho^{[k]}(y)=0\}.
\]
Put $B_0=\{Z,S\}\cup\{P_i^r:r\ge1,1\le i\le r\}$, where
$Z(x)=0$, $S(x)=x+1$, and
$P_i^r(x_1,\ldots,x_r)=x_i$.  All generators have positive arity. A numeral is a finite composition of $Z,S$ and projections, not a nullary generator.

Fix $r\ge1$.  Given earlier total functions
$g:\NN^r\to\NN$, $h:\NN^{r+2}\to\NN$, and
$b:\NN^{r+1}\to\NN$, the notation
\[
 F=\operatorname{SR}_\rho(g,h\mid b)
\]
denotes the $(r+1)$-ary \emph{bounded step-recursion declaration} defined by
\begin{equation}\label{eq:sr}
F(\bar x,0)=g(\bar x),\qquad
F(\bar x,y)=h(\bar x,\rho(y),F(\bar x,\rho(y)))\quad(y>0).
\end{equation}
Strict descent gives uniqueness and totality by induction on $y$. The declaration is \emph{admissible} exactly when $b$ precedes it and
\[
 F(\bar x,y)\le b(\bar x,y)
 \qquad\text{for every }(\bar x,y)\in\NN^{r+1}.
\]
The majorant $b$ certifies admissibility. It is neither a second state nor an evaluated term.  The transition $h$
receives the lower clock address $\rho(y)$ and exactly one previous
numerical value.  The finite acyclic list must declare $g,h,b$ before $F$.
Define $\Alg$ as the smallest class of total numerical functions
obtained from $B_0$ by finite composition and these admissible
$\operatorname{SR}_\rho$ declarations.  Section~\ref{sec:ast} gives the grammar and arity checks.
The bound is non-strict and pointwise on numerical values, not a bound on their binary lengths.
\end{definition}
Numerical arithmetic in specifications is metanotation unless implemented by earlier sources. Boolean
sources are globally $\{0,1\}$-valued. $\one{A}$ denotes a truth value, not an extra primitive.

A parameter-free recursion display abbreviates a recursion with dummy frozen argument $c$: lift its base, step and majorant to arities $1,3,2$, then evaluate at $c=0$. Descent induction preserves the specified function, bound and declaration order.

With a dummy frozen argument, the base $0$, transition $a=\rho(y)$, and clock majorant $y$ define $\rho$. The
base $0$, transition $S(v)$ and the same majorant define $D_\rho$ by descent induction. The tests $\operatorname{ZeroTest}(x)=\mathbf1\{x=0\}$ and $\operatorname{NonzeroTest}(x)=\mathbf1\{x>0\}$ have bases $1/0$ and constant steps $0/1$, bounded by $1$. For $\operatorname{And}(a,b)$ use clock
$a$, frozen $a,b$, base $0$ and step $\one{b>0}$. For $\operatorname{Or}$ use base $\one{b>0}$ and step
$1$. Both have constant-one majorant and normalize arbitrary inputs. Negation is the zero test, and XOR
is $(a\lor b)\land\neg(a\land b)$ on normalized inputs.

Strict descent, without monotonicity, gives $D_\rho(y)\le y$ and one orbit address of each depth $0,\ldots,D_\rho(y)$. The quotient by $x\sim_\rho y\iff D_\rho(x)=D_\rho(y)$ is the interval of attained depths (all of $\NN$ if unbounded).

\begin{lemma}[Synchronizer and comparisons]\label{lem:compare}
The function
\[
\rd(x,0)=x,\qquad \rd(x,y)=\rho(\rd(x,\rho(y)))\quad(y>0)
\]
is source-legal with earlier bound the frozen projection $x$.  Its depth and numerical bounds are
\[
\depth(\rd(x,z))=\max\{\depth(x)-\depth(z),0\},\quad 0\le\rd(x,z)\le x.
\]
Consequently, $\gtd(x,z)=\one{\rd(x,z)>0}$ and $\ged(x,z)=\one{\rd(z,x)=0}$ compare represented depths.  In particular, the explicit equality source is
$\eqd(x,z)=\operatorname{And}(\ged(x,z),\ged(z,x))$.
\end{lemma}
\begin{proof}
Induction on $D_\rho(z)$ gives $\rd(x,z)=\rho^{[D_\rho(z)]}(x)$. All steps are downward, hence the bound $x$ and all depth comparisons follow.
\end{proof}

Let an earlier function satisfy $u(v)\le v$. Define $\operatorname{Switch}_{u}(v,c)$ by recursion on $c$, with base $v$, positive step $u(v)$ and bound $v$. It returns $v$ when $c=0$ and $u(v)$ otherwise.

\begin{lemma}[Canonical pointer, lift and capped arithmetic]\label{lem:arith}
There exist earlier-staged functions $\can(B,z)$, $\lift(B,z)$, $\add(B,x,z)$ and $\mul(B,x,z)$ in $\Alg$
whose outputs are numerically bounded by $B$ on \emph{every} input and whose depths, with $t=\depth(B)$,
satisfy
\begin{align*}
\depth(\can(B,z))&=\min(t,\depth(z)),\\
\depth(\lift(B,z))&=\min(t,\depth(z)+1),\\
\depth(\add(B,x,z))&=\min(t,\depth(x)+\depth(z)),\\
\depth(\mul(B,x,z))&=\min(t,\depth(x)\depth(z)).
\end{align*}
In fact, $\can(B,z)$ and $\lift(B,z)$ are the \emph{unique
addresses on the $B$-orbit} of the displayed depths.
\end{lemma}
\begin{proof}
With frozen $B,z$, start at $B$ and use a fold whose transition applies $\rho$ to the state iff $D_\rho(a)\ge D_\rho(z)$ for the supplied lower address $a$. Use $\operatorname{Switch}_\rho$ and earlier bound $B$. Evaluating at clock $B$ makes exactly $\max(t-D_\rho(z),0)$ downward steps. This defines $\can$; the strict test $>$ makes $\max(t-D_\rho(z)-1,0)$ steps, defining $\lift$. All states remain on the $B$-orbit even for independent clocks. Next declare
\[
\begin{array}{ll}
\add(B,x,0)=\can(B,x), & \add(B,x,z)=\lift(B,\add(B,x,\rho(z))),\\
\mul(B,x,0)=0, & \mul(B,x,z)=\add(B,\mul(B,x,\rho(z)),x)\quad(z>0).
\end{array}
\]
Both use earlier bound $B$, since the initial and transition values are bounded by $B$. Depth induction gives the capped identities. Every output lies on the $B$-orbit and $\can,\lift$ therefore select its unique address of the required depth.
\end{proof}

\begin{remark}[Selecting two bounded pointers]
A selector $\operatorname{Sel}(B,u,w,c)$ is source-legal: use a recursion on $c$ with base $\can(B,u)$,
positive-step value $\can(B,w)$, and bound the earlier projection $B$.  Thus even malformed selectors and
clocks have outputs $\le B$.  This differs from assuming an unbounded numerical conditional.
\end{remark}

\section{Source syntax and earlier majorants}\label{sec:ast}
A source program is a finite ordered list of positive-arity nodes
\begin{equation}\label{eq:grammar}
 Z,\quad S,\quad P_i^r,\quad \operatorname{Comp}(q;e_1,\ldots,e_m),\quad \SR(g,h\mid b),\qquad r\ge1.
\end{equation}
All references point backward. The declarations form a DAG with edges from each node to its dependencies. The list orders dependencies first. Shared declarations need not be duplicated in the unfolded syntax tree. Composition denotes $q(e_1(\bar x),\ldots,e_m(\bar x))$ and is $r$-ary for $q$ of arity $m$ and $r$-ary $e_i$. An
$r+1$-ary fold has component arities $(r,r+2,r+1)$ and the all-input bound of
Definition~\ref{def:algebra}. Weakening, numerals and permutations are compositions. Admissibility is a semantic condition. We do not assume it is decidable.

\begin{lemma}[Invariant-preserving fold rule]\label{lem:source-sound}
Suppose earlier source functions $g(B,\bar u)$ and $h(B,\bar u,a,v)$
satisfy, for all numerical $B,\bar u,a$,
\begin{equation}\label{eq:inv-bound}
 0\le g(B,\bar u)\le B,
 \qquad 0\le v\le B\ \Longrightarrow\
 0\le h(B,\bar u,a,v)\le B.
\end{equation}
Then $F=\SR(g,h\mid b)$ with the earlier budget projection
$b(B,\bar u,y)=B$ is admissible and satisfies $0\le F(B,\bar u,y)\le B$
for \emph{every} numerical input, including off-diagonal clocks
$y\ne B$.  In particular, an unrestricted bound
$0\le h(B,\bar u,a,v)\le B$ suffices, and the identical implication
holds with the earlier constant majorant $1$ instead of $B$.
\end{lemma}
\begin{proof}
Induct on the depth of any clock $y$. The base lies in $[0,B]$. By~\eqref{eq:inv-bound}, each positive step preserves this interval.  No bound on unreachable
states $v>B$ or relation between $y$ and $B$ is needed.  The $[0,1]$
variant is identical.
\end{proof}

Write $f:\mathsf{Bool}$ for a globally Boolean source, $f:\mathsf{Box}(x_i)$ for $0\le f\le x_i$, and $h:\mathsf{Inv}(B)$ for $0\le v\le B\Rightarrow0\le h(B,\bar u,a,v)\le B$. These are universal proof obligations, not decidable types.

\begin{proposition}[Certificate rules and primitive contracts]\label{prop:cert-rules}
With matching arities and strictly earlier references, zero and projections have their indicated box contracts; Boolean outer functions preserve $\mathsf{Bool}$ under composition, and box inequalities are preserved by substitution. A fold with base $\mathsf{Box}(B)$ and step $\mathsf{Inv}(B)$ has earlier projection bound $B$; Boolean base and step admit the constant bound $1$. The constructions of Section~\ref{sec:model}, in their stated order, give the following global contracts:
\begin{enumerate}[label=(\roman*),nosep]
\item $\rho(y),D_\rho(y)\le y$, $\rd(x,z)\le x$, $\operatorname{Switch}_\rho(v,c)\le v$;
\item zero/nonzero tests, Boolean connectives and $\gtd,\ged,\eqd$ in $\mathsf{Bool}$;
\item $\can(B,z),\lift(B,z),\add(B,u,v),\mul(B,u,v),\operatorname{Sel}(B,u,v,c),e_B=\lift(B,0)$ in $\mathsf{Box}(B)$.
\end{enumerate}
\end{proposition}
\begin{proof}
Substitution gives the composition rules and Lemma~\ref{lem:source-sound} the fold rules. The contracts are the all-input bounds of the constructions in Section~\ref{sec:model}.
\end{proof}
Throughout, declarations are emitted in topological order using these contracts unless a separate invariant is specified.

\begin{lemma}[Fixed-depth guards and addresses]\label{lem:fixed-depth}
For every fixed integer $s\ge0$, there are globally Boolean,
oracle-free compositions $\operatorname{EqDepth}_s(B)$,
$\operatorname{LeDepth}_s(B)$, and $\operatorname{GeDepth}_s(B)$
testing $D_\rho(B)=s$, $D_\rho(B)\le s$, and $D_\rho(B)\ge s$ using
only the completed $\rho$ and Boolean primitives.  When $D_\rho(B)=s$,
each $\rho^{[s-j]}(B)$ ($0\le j<s$) is the canonical address of depth
$j$ and satisfies $\rho^{[s-j]}(B)\le B$ on all inputs.
\end{lemma}
\begin{proof}
Put $z_s(B)=\rho^{[s]}(B)$ ($z_0(B)=B$).  Then
$\operatorname{LeDepth}_s(B)=\one{z_s(B)=0}$,
$\operatorname{GeDepth}_0(B)=1$,
$\operatorname{GeDepth}_s(B)=\one{z_{s-1}(B)>0}$ ($s\ge1$), and
$\operatorname{EqDepth}_s=\operatorname{LeDepth}_s\land\operatorname{GeDepth}_s$.
Strict descent decreases depth by $1$ at each positive step, giving the semantics and $z_{s-j}(B)\le B$.
\end{proof}

\section{Canonical addresses and bounded tuple counting}\label{sec:tuple}
\begin{definition}[Canonical orbit representatives]\label{def:reps}
For $t=D_\rho(B)$ put $a_j(B)=\rho^{[t-j]}(B)$ ($0\le j\le t$), so $a_0=0$, $a_t=B$ and $D_\rho(a_j)=j$. For a Boolean numerical source $P(B,\bar u,z_1,\ldots,z_k)$ put
\[
 P^\sharp_{B,\bar u}(\bar j)=P(B,\bar u,a_{j_1}(B),\ldots,a_{j_k}(B)),\qquad \bar j\in[0,t)^k.
\]
For $k=0$ this is $P(B,\bar u)$. The canonical grid consists of the corresponding tuples $(B,a_{j_1},\ldots,a_{j_k})$. These representatives are metanotation, not additional generators. Depth invariance in the last $k$ arguments means invariance under componentwise $\sim_\rho$; counting canonical entries does not require it.
\end{definition}

\subsection{A radix counter}\label{sec:optimized}
The canonical $B$-orbit pointers have depths $0,\ldots,t$, where $t=D_\rho(B)$. Radix $\beta=t+1$ uses all of these depths. No new arithmetic primitive is needed.

\begin{lemma}[Totalized radix-$(t+1)$ addition]\label{lem:optimized-digit}
There are finite compositions $\operatorname{Sum}_{+}$ and
$\operatorname{Carry}_{+}$ of previously source-defined functions,
with $0\le\operatorname{Sum}_{+},\operatorname{Carry}_{+}\le B$ on
\emph{all} numerical arguments, such that whenever
$t=D_\rho(B)\ge1$, $U=D_\rho(u)\le t$,
$V=D_\rho(v)\le t$ and $C=D_\rho(c)\in\{0,1\}$, their outputs satisfy
\[
 U+V+C=D_\rho(\operatorname{Sum}_{+}(B,u,v,c))
 +(t+1)D_\rho(\operatorname{Carry}_{+}(B,u,v,c)).
\]
The carry has depth at most one.  If these hypotheses fail, both
outputs are zero.  The construction adds no recursion after the primitive library of
Proposition~\ref{prop:cert-rules} has been declared.
\end{lemma}
\begin{proof}
Put $u'=\can(B,u)$, $v'=\can(B,v)$, $q=\rd(B,v')$. Define $e=\gtd(u',q)$ and
\[
 \operatorname{Rem}_{+}(B,u,v)=\operatorname{Sel}(B,\add(B,u',v'),\rho(\rd(u',q)),e).
\]
For valid operands $D_\rho(q)=t-V$, so $e=1$ iff $U+V\ge t+1$. The two branches have depths $U+V$ (no overflow) and $U+V-t-1$ (overflow); both are globally bounded by $B$ by Proposition~\ref{prop:cert-rules}. Thus $U+V=D_\rho(\operatorname{Rem}_{+})+(t+1)e$. Apply the binary step to $(u,v)$ and then to its remainder and $c$, obtaining final remainder $r$ and overflow bits $e_1,e_2$. They cannot both occur, as $U+V+C<2(t+1)$. For the conjunction $G$ of the earlier depth tests $t\ge1,U,V\le t,C\le1$, set
\[
 \operatorname{Sum}_{+}=\operatorname{Sel}(B,0,r,G),\qquad
 \operatorname{Carry}_{+}=\operatorname{Sel}(B,0,e_B,G\wedge(e_1\vee e_2)).
\]
All operations are completed compositions, and the same contracts certify the bounds even when $G=0$. The guarded identity follows.
\end{proof}

\begin{theorem}[Fixed-arity tuple counting]\label{thm:optimized-counter}
Fix $k\ge1$ and an earlier globally Boolean source predicate
$P(B,\bar u,z_1,\ldots,z_k)$.  There exist $k$ completed
numerically $B$-bounded digit functions $d^+_0,\ldots,d^+_{k-1}$
for which, with $t=D_\rho(B)\ge1$ and the same canonical orbit
representatives as Definition~\ref{def:reps},
\[
\boxed{\quad
 \#\{\bar j\in[0,t)^k:P^\sharp_{B,\bar u}(\bar j)=1\}
 =\sum_{i=0}^{k-1}(t+1)^iD_\rho(d_i^+(B,\bar u)).\quad}
\]
All generated recursions follow \eqref{eq:sr} and use strictly earlier
$B$-projection majorants valid on every input. Their number
does not depend on $t$.  The result holds also for $t=1$.
\end{theorem}
\begin{proof}
We give the common digit-prefix construction, also for dependent clock trees: each of a fixed number of nested clocks may depend on earlier lower orbit addresses. Freeze $B$ and all enclosing parameters. Write $\beta=t+1$ and fix a digit width $h$. A Boolean leaf contributes the pointer $0$ or $e_B$ in digit zero, other digits zero. Suppose the completed child counter at lower address $a$ has digits $I_j(a)$ ($0\le j<h$), padding with zeros when necessary. At an outer clock $C$ emit, successively for $j=0,\ldots,h-1$,
\[
\begin{aligned}
 C_0(a)&=0,\\
 C_j(a)&=\operatorname{Carry}_{+}(B,E_{j-1}(a),I_{j-1}(a),C_{j-1}(a)) &&(j>0),\\
 E_j&=\SR(0,\,\operatorname{Sum}_{+}(B,v,I_j(a),C_j(a))\mid B).
\end{aligned}
\]
Here $0,B$ denote the appropriate earlier base and projection, and $a,v$ are the supplied lower address and previous state. Read $E_j(C)$. With $r$ additional frozen parameters the arities of $C_j,h_j,g_j,b_j,E_j,E_j(C)$ (where $h_j,g_j,b_j$ are the transition, base and majorant) are $r+2,r+3,r+1,r+2,r+2,r+1$, respectively, for fixed $C$ as a completed clock expression. Every reference points backward. The bounds of Lemma~\ref{lem:optimized-digit} apply even to unrelated clocks and malformed arguments.

At each orbit prefix the digits represent the accumulated child sum modulo $\beta^h$: the addition identity gives the usual ripple carries, with the top carry discarded. When needed, after completing the digit folds compute the top carry $C_h(a)$ by the same formula and append a Boolean fold, base zero, bound one and step
\[
 E_{\rm new}=E_{\rm old}\lor E_{\rm child}(a)\lor[C_h(a)>0].
\]
This flags exactly whether the nonnegative sum is at least $\beta^h$ (an overflowed summand cannot be cancelled). Induction on orbit prefixes proves both assertions. Induction from the leaves outwards, followed by finite ripple additions with the same overflow rule, counts any finite forest. Only completed lower-digit folds are used, not simultaneous state. All operations remain bounded at $t=0$, where no radix identity is needed. Oracle-free clocks and leaves yield oracle-free counters.

For the stated grid use clock $B$ at every level, with width $q$ for a $q$-dimensional slice. Its count is at most $t^q<\beta^q$, including every partial sum, so omit the overflow folds and pad child digits as above. Induction on $q$ gives the asserted count with exactly $\sum_{q=1}^k q=k(k+1)/2$ added folds.
\end{proof}

\begin{lemma}[Source-order-safe lexicographic comparison]\label{lem:lex-order}
Let $d_j,e_j$ ($0\le j<h$) be earlier bounded depth-digit pointers, with depths below a common radix $\beta\ge2$ on the intended domain. Numerical boundedness alone does not ensure this for nonmonotone descents. The Boolean comparison of $\sum_{j<h}D_\rho(d_j)\beta^j$ with $\sum_{j<h}D_\rho(e_j)\beta^j$ is given by the ascending compositions
\[
 L_{-1}=0,\qquad L_j=\gtd(d_j,e_j)\lor(\eqd(d_j,e_j)\land L_{j-1}).
\]
Then $L_{h-1}=1$ exactly when the first number is greater. No extra fold or majorant is needed.
\end{lemma}
\begin{proof}
A difference at position $j$ overrides every lower digit because $\sum_{i<j}(\beta-1)\beta^i=\beta^j-1$. Equal digits defer to $L_{j-1}$, proving the comparison by induction.
\end{proof}

\section{Exact oracle-sensitive counting degrees}\label{sec:oracle-degree}
\subsection{Source degree and query lower bounds}
\begin{definition}[Oracle sources and degree]\label{def:oracle-degree}
Fix $k\ge1$ and adjoin one $(k+1)$-ary Boolean initial function
$P:\mathbb N^{k+1}\to\{0,1\}$ to $B_0$.  The source must be total for \emph{every} interpretation of $P$. Each earlier majorant must hold on \emph{all} inputs for \emph{all} oracles.  For a
finite source-declaration DAG define
\[
\begin{split}
\delta_P(P)&=0, \quad
\delta_P(Z)=\delta_P(S)=\delta_P(P_i^r)=-\infty,\\
\delta_P(G\circ(H_1,\ldots,H_r))
 &=\max\{\delta_P(G),\delta_P(H_1),\ldots,\delta_P(H_r)\},\\
\delta_P(\operatorname{SR}_\rho(g,h\mid b))
 &=\max\{\delta_P(g),\,1+\delta_P(h),\,\delta_P(b)\}.
\end{split}
\]
Here $1+(-\infty)=-\infty$.  Bounds are \emph{static proof data}. The evaluator does not query $P$ to check them.
The addition of $\delta_P(b)$ is a conservative syntactic convention. Superscript $P$ denotes evaluation with that oracle. Degree minima range over fixed legal sources computing the specified functional for every oracle, not over programs chosen separately for each oracle.
Use the canonical addresses $a_j(B)$ of Definition~\ref{def:reps}, with $t=D_\rho(B)$. Let
$\operatorname{MAJ}^{\rho}_k(P,B)$ be strict majority of
$P(B,a_{j_1}(B),\ldots,a_{j_k}(B))$ over $\bar j\in[0,t)^k$,
with output $0$ when $t=0$.
\end{definition}

\paragraph{Evaluation convention.} Evaluate each composition argument once (in its listed order), then its outer function. For a recursion evaluate the base once, then the transition once at each positive orbit step, in ascending depth order. Shared declarations are not memoized. Count every executed oracle call, including repeats. The fixed descent is treated as an external operation, independent of $P$ (no computability is assumed).

\begin{proposition}[Fixed-coordinate majorants in the minimal basis]\label{prop:coordinate-anchor}
For every positive-arity legal minimal-basis source $F$ of arity $m$ there exist a fixed index $i\in\{1,\ldots,m\}$ and constant $c\ge0$ such that
\[
 F^P(x_1,\ldots,x_m)\le x_i+c
\]
on all inputs and all Boolean interpretations. The same holds for uniformly legal sources with fresh Boolean coin leaves. Consequently numerical maximum and unrestricted numerical selection are not definable in the minimal basis, for any strict descent.
\end{proposition}
\begin{proof}
Induct on the declaration DAG. Zero, successor, projections and Boolean leaves have the stated property. In a composition, the fixed controlling argument of the outer function is supplied by one inner function, which has its own fixed controlling argument; add the constants. A recursion inherits the controlling coordinate of its earlier majorant, by uniform admissibility. For maximum of two independently varying inputs, neither coordinate can bound the output up to a constant. For the total numerical selector $\operatorname{choose}(a,b,c)=a$ if $c=0$ and $b$ otherwise, varying $a$ with $c=0$ excludes a bound anchored in $b$ or $c$, and varying $b$ with $c=1$ excludes a bound anchored in $a$. The inability to select between independent numerical arguments does not prevent selection between completed unary sources with a common earlier bound.
\end{proof}

\begin{corollary}[Oracle-free majorant normal form]\label{cor:majorant-normal}
Every uniformly legal source in the minimal basis, also with fresh Boolean coins, admits a semantics-preserving normalization in which each majorant is a successor iterate of a projection. The normalization never increases any oracle degree. In particular the minimum degree is identical whether or not the static majorant term $\delta_i(b)$ is included in Definition~\ref{def:oracle-degree}.
\end{corollary}
\begin{proof}
For each earlier majorant $b$, Proposition~\ref{prop:coordinate-anchor} gives a fixed coordinate $x_j$ (possibly the clock) and constant $c$ with $b\le S^c(x_j)$ uniformly, including all coin streams. Replace $b$ by this earlier oracle-free composition. Induction on declarations preserves every computed value (with the same coin stream under the stipulated evaluator), and preserves legality since the new bound dominates the old one. The new degree, by induction, is at most the degree computed with the majorant terms omitted in the original DAG. The converse inequality between the minima follows from the definition. Unused declarations may be deleted. No decidability of majorant verification is claimed.
\end{proof}

\begin{lemma}[Uniform source query bound and record budgets]\label{lem:oracle-query}
For every fixed legal oracle source $G$, let $\delta_P(G)=d$ as in
Definition~\ref{def:oracle-degree}, and write
$H(M)=\max_{0\le z\le M}D_\rho(z)$.  If $d\ge0$ there are
integer constants $A_G\ge1$ and $c_G\ge0$, depending on its finite
source DAG but not on the oracle, for which the call-by-value
evaluator (which does not evaluate bound certificates) satisfies
\begin{equation}\label{eq:uniform-query}
 Q_G(M):=\sup_{P}\max_{\max\bar x\le M}
 \#\{\text{oracle calls while evaluating }G^P(\bar x)\}
 \le A_G\bigl(H(M+c_G)+1\bigr)^d.
\end{equation}
If $d=-\infty$, $Q_G(M)=0$.  Moreover, for unbounded $D_\rho$
there is, for every $t\ge0$, a first-record budget $B_t$ with
$D_\rho(B_t)=H(B_t)=t$. Consequently
$Q_G(B_t)\le A'_G(t+1)^d$ for $d\ge0$.
Neither monotonicity nor computability of $\rho$ is required.
\end{lemma}
\begin{proof}
Structural induction gives the oracle-uniform additive-maximum invariant
\begin{equation}\label{eq:linear-growth}
 E^P(\bar x)\le\max(\bar x)+a_E
\end{equation}
for some $a_E\ge0$. Generators, including Boolean $P$, satisfy the bound. Composition adds constants. A fold inherits the bound from its earlier majorant $b$. Thus at input bound $M$,
$G=F(E_1,\ldots,E_s)$ has
\[
 Q_G(M)\le\sum_i Q_{E_i}(M)+Q_F(M+\max_i a_{E_i}).
\]
For $G=\SR(g,h\mid b)$, every lower clock is $\le M$ and every previous state is $\le M+a_b$
by~\eqref{eq:linear-growth} for $b$. There are at most $H(M)$ transitions and one base call, so
\begin{equation}\label{eq:sr-query-recurrence}
 Q_G(M)\le Q_g(M)+H(M)Q_h(M+a_b).
\end{equation}
The evaluator skips the bound. Since $H$ is nondecreasing, the two inequalities prove~\eqref{eq:uniform-query} by induction. Take the maximum argument shift and add the constants. The degree rule absorbs the transition factor $H(M)$. A $-\infty$ degree
contributes zero calls, including when $h$ is oracle-free.

Since $\rho(z)<z$ for $z>0$, $D_\rho(z)\le1+H(z-1)$, hence $H(0)=0$ and $0\le H(z)-H(z-1)\le1$. If
unbounded, the first budget $B_t$ with $H(B_t)=t$ satisfies $D_\rho(B_t)=t$ and $H(B_t+c_G)\le
t+c_G$. Substitution gives $Q_G(B_t)\le A_G(c_G+1)^d(t+1)^d$.
\end{proof}

\begin{theorem}[Symmetric aggregation obstruction]
\label{thm:symmetric-obstruction}
Suppose $D_\rho$ is unbounded and $k\ge1$.  Let $\Psi^P(B)$ be a
functional of an arbitrary $(k+1)$-ary Boolean oracle $P$, taking values
in an arbitrary codomain $Y$ (in particular $Y=\mathbb N$ or $\{0,1\}$),
such that along an unbounded sequence of depths $t$ at first-record
budgets $B_t$, there is a nonconstant map
$s_t:\{0,\ldots,t^k\}\to Y$ satisfying, for every oracle $P$,
\[
 \Psi^P(B_t)=s_t\!\left(\sum_{\bar j\in[0,t)^k}
   P\bigl(B_t,a_{j_1}(B_t),\ldots,a_{j_k}(B_t)\bigr)\right).
\]
In particular, no off-grid oracle values affect $\Psi^P(B_t)$ on these
record budgets.  The worst-case deterministic decision-tree lower bound is $t^k$ oracle calls at each such budget. For $Y=\mathbb N$ or a fixed injective numerical representation of $Y$, any fixed legal source computing the represented output has $\delta_P\ge k$. This includes thresholds, parity, modular predicates and numerical digit pointers. No uniform source-definability of $s_t$ is asserted.
\end{theorem}
\begin{proof}
At such a record budget put $n=t^k$ and choose adjacent weights $i,i+1$ with $s_t(i)\ne s_t(i+1)$. Answer
off-grid queries by zero, repeated queries consistently, and new grid queries by one for the first $i$
and zero thereafter. After $r<n$ distinct grid queries, $u=\min(r,i)$ ones are known. The possible weights form $[u,u+n-r]$. Both $i$ and $i+1$ belong to this interval. Thus a deterministic evaluator cannot stop
before querying all $n$ grid locations. Lemma~\ref{lem:oracle-query} gives at most $A'_G(t+1)^d$ calls at
record depth $t$ for degree $d\ge0$, contradicting $t^k/(t+1)^d\to\infty$ when $d<k$. Degree $-\infty$
makes no calls and is excluded by any nonconstant slice.
\end{proof}

\subsection{Modular accumulators and Chinese remainder theorem (CRT) reconstruction}
\begin{lemma}[Bounded modular accumulators]\label{lem:oracle-mod}
For any strict descent there are oracle-free sources
$\operatorname{IncMod},\operatorname{Rem},\operatorname{AddMod}$, and
$\operatorname{MulMod}$ with contract $\mathsf{Box}(B)$ (all-input
majorant $B$).  Whenever $M$ is a canonical $B$-orbit pointer of depth
$m\in[1,D_\rho(B)]$, $\operatorname{IncMod}(B,M,s)$ computes
$(D_\rho(s)+1)\bmod m$ for reduced states $0\le D_\rho(s)<m$, while
$\operatorname{Rem}(B,M,y)$, $\operatorname{AddMod}(B,M,u,y)$, and
$\operatorname{MulMod}(B,M,u,y)$ compute $D_\rho(y)\bmod m$,
$(D_\rho(u)+D_\rho(y))\bmod m$, and $D_\rho(u)D_\rho(y)\bmod m$ as
canonical $B$-orbit pointers for arbitrary operands (returning $0$ when
$m=0$).
\end{lemma}
\begin{proof}
Put $v=\lift(B,\can(B,s))$ and let $\operatorname{IncMod}(B,M,s)$ return
$v$ when $m>0$, $D_\rho(\can(B,s))<m$, and $D_\rho(v)<m$, and $0$
otherwise ($\mathsf{Box}(B)$ by Proposition~\ref{prop:cert-rules}).
Declare $\operatorname{Rem}(B,M,y)$ (base $0$, step $\operatorname{IncMod}$),
$\operatorname{AddMod}(B,M,u,y)$ (base $\operatorname{Rem}(B,M,u)$, step
$\operatorname{IncMod}$), and $\operatorname{MulMod}(B,M,u,y)$ (base
$0$, step $\operatorname{AddMod}(B,M,\text{state},u)$), each with
earlier majorant $B$ (admissible by Lemma~\ref{lem:source-sound}).
For $m>0$, each fold starts and remains reduced. For $m=0$, it returns $0$. Descent induction proves the modular identities.
\end{proof}

\begin{lemma}[An explicit large-depth CRT threshold]\label{lem:crt-threshold}
For each fixed $k\ge1$ put
\[
 T_k=k!+k(k+1)/2+1.
\]
For every $t\ge T_k$, the residue vector modulo
$t,t-1,\ldots,t-k$ uniquely determines each integer
$N\in[0,t^k]$.  Pairwise coprimality is not required.
\end{lemma}
\begin{proof}
For $n_i=t-i$ and $L=\operatorname{lcm}_i n_i$, choose for each prime $p$ an index $j$ maximizing $v_p(n_j)$. Then $v_p(n_i)\le v_p(|i-j|)$ for $i\ne j$, so $\prod_i n_i/L$ divides $k!$ (cf.\ \cite{FarhiKane2009}). Hence
\[
 L\ge\frac{\prod_{i=0}^k(t-i)}{k!}\ge t^k\frac{t-k(k+1)/2}{k!}>t^k\qquad(t\ge T_k).
\]
Equal residues imply a difference divisible by $L$, proving uniqueness.
\end{proof}

Lossless residues with moduli at most $t$ require at least $k+1$ coordinates ($t^r\ge t^k+1$); a chosen list works exactly when its LCM exceeds $t^k$.

\begin{lemma}[Generic modular residue sources]\label{lem:crt-sources}
Fix $k\ge1$ and $0\le i\le k$. There is a uniformly admissible source $R_i^P(B)$ with contract $\mathsf{Box}(B)$ and
$\delta_P(R_i^P)\le k$ such that, whenever $t=D_\rho(B)\ge T_k$,
$0\le D_\rho(R_i^P(B))<t-i$ and
\[
 D_\rho(R_i^P(B))\equiv
 \#\{\bar j\in[0,t)^k:P(B,a_{j_1}(B),\ldots,a_{j_k}(B))=1\}
 \pmod{t-i}.
\]
\end{lemma}
\begin{proof}
We use the following modular forest construction. Fix a canonical modulus pointer $M$ and a finite list of nested, oracle-free clocks, possibly depending on earlier lower addresses and independent frozen parameters. At a Boolean leaf $L$ use $\operatorname{Sel}(B,0,\lift(M,0),L)$ as its reduced residue (zero for modulus zero). Given a completed child residue $R(a)$, emit the fold with base zero, step $\operatorname{AddMod}(B,M,v,R(a))$, earlier bound $B$, and read it at the corresponding completed clock. Lemmas~\ref{lem:oracle-mod} and~\ref{lem:source-sound} ensure global bounds; orbit induction gives the sum modulo $D_\rho(M)$ at positive modulus. Finite lists are combined by oracle-free modular addition. For a degree-zero leaf, each nesting adds at most one to oracle degree; clocks and combining operations add none. The construction is valid for independently frozen parameters and clocks exceeding $B$, and all query addresses inherited from the leaves are independent of accumulator states.

For $R_i^P$ take $M=\rho^{[i]}(B)$, the $k$ nested clocks all equal to $B$, and leaf $P(B,\bar z)$. The stated depth and degree follow.
\end{proof}

\begin{lemma}[Oracle-free residue matching]\label{lem:crt-decoder}
For fixed $k$, there is an earlier-majorant, globally Boolean oracle-free source $Q(B,\bar u,\bar d)$ testing whether the ordinary base-$t$ word $\bar d$ represents a count with the supplied residues modulo $t,t-1,\ldots,t-k$, where $t=D_\rho(B)\ge T_k$. The exceptional count $t^k$ is tested separately by $D_\rho(u_i)\equiv i^k\pmod{t-i}$ with valid-residue guards.
\end{lemma}
\begin{proof}
Put $M_i=\rho^{[i]}(B)$ (depth $m_i=t-i>0$) and let $c_i(B)$ be the
canonical depth-$i$ pointer ($i$ fixed lifts).  Let $d_j$ be canonical digit pointers with $0\le D_\rho(d_j)<t$. They encode $N=\sum_{j=0}^{k-1}D_\rho(d_j)t^j<t^k$. Since $t\equiv i\pmod{m_i}$,
\begin{equation}\label{eq:horner-residue}
 N\bmod m_i=\left(\sum_{j=0}^{k-1}D_\rho(d_j)i^j\right)\bmod m_i,
\end{equation}
Evaluate this residue by Horner composition. Start with $x_{k-1}=\operatorname{Rem}(B,M_i,d_{k-1})$ and set
\[
 x_j=\operatorname{AddMod}\bigl(B,M_i,\operatorname{MulMod}(B,M_i,x_{j+1},c_i),d_j\bigr)
 \qquad(j=k-2,\ldots,0).
\]
Testing $\eqd(x_0,u_i)$ and $D_\rho(u_i)<m_i$ for all
$0\le i\le k$ defines the oracle-free globally Boolean \emph{residue-matching
predicate} $Q(B,\bar u,\bar d)$ (arity $n+k$, $n=k+2$).
The exceptional test uses $k$ unrolled modular multiplications per modulus. All operations are totalized by Lemma~\ref{lem:oracle-mod}; the predicates are guarded by $t\ge T_k$. Their declaration order is the fixed moduli and pointers, the unrolled modular Horner compositions, and the Boolean conjunctions, with all residue arguments independent. No oracle or simultaneous recursion occurs.
\end{proof}

\subsection{Bounded count reconstruction}
\begin{lemma}[Oracle-free selection of a uniquely marked digit]
\label{lem:digit-selector}
Fix $k\ge1$. Suppose $Q(B,\bar u,d_0,\ldots,d_{k-1})$
is an earlier, globally Boolean, oracle-free source
predicate. Fix a domain of canonical inputs $(B,\bar u)$. Assume that at most one candidate of $k$ lower canonical pointers $(d_0,\ldots,d_{k-1})$ satisfies $Q=1$ at each such input. The candidate depths lie in $[0,D_\rho(B))^k$.
For every $j<k$ there is an oracle-free source
$S_j(B,\bar u)$, bounded by $B$ on all inputs,
that returns the canonical pointer $d_j$ at this candidate (or zero
if the candidate does not exist). All its majorants precede their
recursions and its construction uses exactly $k$ new selection folds after the completed predicate $Q$.
\end{lemma}
\begin{proof}
The same selection rule works over any fixed dependent orbit tree with frozen parameters: start with a bounded canonical payload at a marked leaf, zero at other leaves. For a completed child payload $w(a)$ use a fold with base zero, step $\operatorname{Sel}(B,v,w(a),[w(a)>0])$ and earlier bound $B$, evaluated at the current completed clock. Inducting outwards, this returns the last nonzero payload (in orbit order), or zero if none. The selector certifies all-input bounds even on malformed states. A finite list combines by the same selector. If the unique marked leaf has zero payload, the result is also zero. The frozen bound may be any independently supplied clock, rather than $B$, provided payloads are canonical on that clock on the intended domain.

Here use payload $\operatorname{Sel}(B,0,d_j,Q(B,\bar u,\bar d))$ and $k$ clocks equal to $B$. Each of the $k$ selection folds is oracle-free and the returned pointer is as claimed.
\end{proof}

\begin{theorem}[Bounded counting normal form]\label{thm:digit-normal}
Fix $k\ge1$ and a strict descent $\rho$. Let $t=D_\rho(B)$ and let
$N^P_k(B)$ be the number of true values among the $t^k$ canonical
$k$-tuple queries to the Boolean oracle $P$. There are $k+1$
fixed, legal source programs
\[
 E_k^P(B)\in\{0,1\},\qquad
 V_{k,j}^P(B)\quad (0\le j<k),
\]
each with oracle-sensitive degree at most $k$.  The overflow flag $E_k^P(B)$ is globally Boolean. Each $V_{k,j}^P(B)$ is a canonical $B$-orbit pointer and satisfies
$0\le V_{k,j}^P(B)\le B$ on all inputs.  For $t\ge1$,
also $E_k^P(B)\le B$. At $t=0$ every output is zero.
Writing $d_j=D_\rho(V_{k,j}^P(B))$ for $t\ge1$, we have
\[
  N_k^P(B)=E_k^P(B)t^k+\sum_{j=0}^{k-1}d_jt^j,
  \qquad 0\le d_j<t,
\]
with $d_j=0$ for all $j$ whenever $E_k^P(B)=1$.
Each recursion has an earlier all-input majorant, uniformly in $P$. Each digit selector uses $k$ folds, at most $k^2$ in total. These folds do not raise oracle-sensitive degree.  Moreover, putting
$T=\sup_y D_\rho(y)\in\mathbb N\cup\{\infty\}$, the exact componentwise minimum degrees are
\[
 \min_{V_{k,j}^P}\delta_P(V_{k,j}^P)=
 \begin{cases}
  k,&T=\infty,\\
  0,&2\le T<\infty,\\
  -\infty,&T=1,
 \end{cases}
 \qquad\text{and}\qquad
 \min_{E_k^P}\delta_P(E_k^P)=
 \begin{cases}
  k,&T=\infty,\\
  0,&T<\infty.
 \end{cases}
\]
\end{theorem}
\begin{proof}
For $t\ge T_k$, complete the oracle-free residue matcher (Lemma~\ref{lem:crt-decoder}) and select each of the $k$ ordinary digits using Lemma~\ref{lem:digit-selector}; each uses $k$ oracle-free folds. Test $t^k$ separately by its residues, returning overflow one and zero digits there. Lemma~\ref{lem:crt-threshold} excludes a competing ordinary word. Only then substitute the residue sources of Lemma~\ref{lem:crt-sources}, preserving degree $\le k$, global bounds and canonicality.

For fixed $0<s<T_k$, use guard $G_s=\operatorname{EqDepth}_s$, addresses $z_{s,j}=\rho^{[s-j]}(B)$, and the $s^k$ fixed oracle queries $p_a$. For each valuation $\epsilon$, its Boolean characteristic predicate $\chi_\epsilon=\bigwedge_a[p_a=\epsilon_a]$ marks the constant count $\sum_a\epsilon_a$. Disjoin the overflow valuations and, for each ordinary digit, use a finite chain of bounded selectors choosing its address $z_{s,j}$ when $\chi_\epsilon=1$. At $s=1$ all digits are zero. Combine the finite guarded branches and the large-depth decoder by Boolean operations and bounded selectors; return zeros at $s=0$. All fixed addresses and selections are globally bounded and these finite branches have degree at most zero.

For $T=\infty$, at record depths $t\ge2$ digit $j$ changes across $t^j-1,t^j$ and overflow across $t^k-1,t^k$; Theorem~\ref{thm:symmetric-obstruction} gives the lower bound $k$. For finite $T$ use only finite branches (cutoff $T+1$). At depth $T\ge2$, counts $0,T^j$ distinguish digit $j$ and $0,T^k$ distinguish overflow, excluding $-\infty$. At $T=1$ the digits are identically zero and the flag is nonconstant at depth one.
\end{proof}

\subsection{Universal symmetric aggregation factorization}
Fix $k\ge1$. At budget $B$ of depth $t$, write $\mathcal C_B(N)=(e,d_0,\ldots,d_{k-1})$ for the unique code of $0\le N\le t^k$ in Theorem~\ref{thm:digit-normal}. Here $e$ is the overflow bit and each $d_j$ a canonical numerical pointer (its digit value is $D_\rho(d_j)$). At $t=0$, the code is all zero. In an argument list, a code or tuple is expanded into its coordinates.

\begin{lemma}[Canonical count-realizing oracle]\label{lem:realize-count}
There is a single oracle-free, globally Boolean source
$J(\bar p,B',z_1,\ldots,z_k)$, where $\bar p=(B,e,d_0,\ldots,d_{k-1})$,
such that for every valid code $(e,\bar d)=\mathcal C_B(N)$,
the total Boolean oracle $P_{\bar p}(B',\bar z)=J(\bar p,B',\bar z)$
has exactly $N$ true entries on the canonical $B$-grid.
\end{lemma}
\begin{proof}
Let $A=\bigwedge_{i=1}^k\gtd(B,z_i)$ and compare the code digits $(d_0,\ldots,d_{k-1})$ to
$(z_k,\ldots,z_1)$ using Lemma~\ref{lem:lex-order}. The resulting strict comparison $C$ tests
$R=\sum_{j=0}^{k-1}D_\rho(z_{k-j})t^j<N$ for valid nonoverflow codes with $t\ge2$. Define
$J=A\land(\operatorname{NonzeroTest}(e)\lor C)$, ignoring $B'$. Grid ranks biject onto $[0,t^k)$. Overflow marks the whole grid. At $t=1$, the only tuple and nonoverflow word have zero depths, so $C=0$. At $t=0$, the guard is false. All controls are globally Boolean even for malformed codes.
\end{proof}

\begin{theorem}[Optimal canonical count dimension and degree]\label{thm:optimal-count}
Fix $k\ge1$ and a strict descent $\rho$. Put $t=D_\rho(B)$ and $T=\sup_yD_\rho(y)$. There are $k$ uniformly legal canonical $B$-orbit pointer sources $W_{k,j}^P(B)$, $0\le j<k$, with
\[
 N_k^P(B)=\sum_{j=0}^{k-1}D_\rho(W_{k,j}^P(B))(t+1)^j,
 \qquad 0\le W_{k,j}^P(B)\le B.
\]
All outputs are zero at $t=0$. One declaration list simultaneously attains the exact componentwise minima
\[
 \min\delta_P(W_{k,j}^P)=
 \begin{cases}
 k,&T=\infty,\\
 0,&T<\infty\text{ and }(T+1)^j\le T^k,\\
 -\infty,&T<\infty\text{ and }(T+1)^j>T^k.
 \end{cases}
\]
The count code of Theorem~\ref{thm:digit-normal} and this code admit oracle-free conversions in both directions. Among lossless count representations by $r$ canonical $B$-orbit pointers, with no other oracle-dependent information, the minimum fixed dimension over all budgets is
\[
 r_{\min}=\begin{cases}
 k,&T=\infty,\\
 \min\{r\in\{1,\ldots,k\}:(T+1)^r>T^k\},&T<\infty.
 \end{cases}
\]
At a single depth $t\ge1$, replace $T$ by $t$ in the finite formula. At $t=0$ the empty code suffices. Lossless means that $B$ and the pointers uniquely determine the count. The dimension bounds apply even to codes not defined by sources.
\end{theorem}
\begin{proof}
Apply Theorem~\ref{thm:optimized-counter} to the oracle-free count-realizing matrix of Lemma~\ref{lem:realize-count}, keeping the ordinary count code as independent parameters. Its outputs are canonical, globally $B$-bounded radix-$(t+1)$ pointers, zero at $t=0$. Complete this conversion before composing with Theorem~\ref{thm:digit-normal}; the degree is at most $k$ (at most zero for bounded depth).

Digit $j$ changes across $(t+1)^j-1,(t+1)^j$ precisely when $(t+1)^j\le t^k$. For $j<k$, $t^k/(t+1)^j$ increases with $t>0$ and tends to infinity. Thus the symmetric obstruction applies at sufficiently large record depths for unbounded $T$; for finite $T$, nonconstant digits at the attained depth $T$ exclude degree $-\infty$, while the remaining digits are identically zero and may be emitted without oracle leaves. This attains all minima simultaneously.

For dimension $r$, cardinality requires $(t+1)^r\ge t^k+1$. Truncation to $r$ radix digits suffices whenever this holds. Monotonicity of $t^k/(t+1)^r$ for $r\le k$ proves the finite-$T$ formula; unbounded $T$ excludes $r<k$ by the same inequality. At zero depth no digits are needed.

For the inverse conversion, test the overflow code and search all ordinary lower-orbit digit words, comparing their converted radix words to the supplied one by depth equality. Exactly one code matches on valid input. The overflow test supplies the flag, and Lemma~\ref{lem:digit-selector} selects each ordinary digit (default zero); use zero at $t=0$. Append zero pointers to truncated words first. These are all oracle-free bounded operations.
\end{proof}

\begin{lemma}[Uniform oracle elimination by frozen parameters]\label{lem:oracle-substitution}
Let $F$ be uniformly legal for all simultaneous interpretations of a fixed finite family of Boolean oracle leaves $P_i$ of arities $a_i$. For earlier oracle-free globally Boolean $J_i(\bar p,\bar z_i)$ with $|\bar z_i|=a_i$ and a common nonempty frozen parameter tuple $\bar p$, put $P_{i,\bar p}(\bar z_i)=J_i(\bar p,\bar z_i)$. Every declaration $G$ of arity $m$ translates into an oracle-free source $G^*(\bar p,\bar x)$ of arity $|\bar p|+m$ computing $G^{P_{\bar p}}(\bar x)$ on every input, with earlier all-input majorants. The same translation works if $F$ has fresh Boolean coin leaves, provided the substitutions $J_i$ are deterministic and admissibility is uniform in the coins. It also works in the basis enlarged by deterministic numerical maximum and total numerical selection, with translated declarations in that basis. With the same sequential coin stream the original and translated evaluations then have identical original invocation arguments (after dropping the frozen parameters), states and outputs; the additional evaluations of $J_i$ consume no coins.
\end{lemma}
\begin{proof}
Emit the $J_i$ first, then traverse the DAG, weakening initial functions by $\bar p$ and replacing $P_i$ by $J_i$. Translate composition to $Q^*(\bar p,H_1^*(\bar p,\bar x),\ldots,H_\ell^*(\bar p,\bar x))$ and a fold to $G^*=\SR(g^*,h^*\mid b^*)$, clock last, with arities increased by $|\bar p|$. Every parameter tuple, including malformed codes, gives total Boolean oracles. Descent induction and uniform legality yield
\[
 G^*(\bar p,\bar x,y)=G^{P_{\bar p}}(\bar x,y)\le b^{P_{\bar p}}(\bar x,y)=b^*(\bar p,\bar x,y),
\]
interpreting the recurrence before certifying it. Thus each earlier bound is valid. In the enlarged basis, max and selection are bounded by the maximum of their arguments; the additive-maximum induction of Lemma~\ref{lem:oracle-query} applies unchanged. Normalize each bound to the earlier oracle-free $S^c(\max_j x_j)$ for sufficiently large fixed $c$, or use Corollary~\ref{cor:majorant-normal} in the minimal basis. This preserves evaluated values and does not increase degree.

For coins use these deterministic majorants (uniform admissibility is over all independent streams for bound and evaluated source). Weaken coin leaves and couple the evaluators by the same stream. Induction on declarations and ordered orbit steps shows equality of corresponding invocation arguments and states: only deterministic $J_i$ evaluations are inserted, so the next consumed coin agrees. The same recurrence argument with the normalized bounds certifies every stream. No oracle leaves remain, even in bounds; coin leaves are retained.
\end{proof}

\subsection{Symmetric factorization and depth-indexed degrees}
Fix independent Boolean oracle leaves $P_i$ of arities $k_i+1$, $1\le i\le m$, with simultaneous uniform legality. Define $\delta_i$ by Definition~\ref{def:oracle-degree}, assigning zero to $P_i$ and $-\infty$ to the others; write $N_i(B)$ and $\mathcal C_{B,i}$ for the corresponding count and code.

\begin{theorem}[Symmetric factorization and depth-indexed degree vectors]\label{thm:block-factorization}
For any budget-indexed family $s_B:\prod_i[0,D_\rho(B)^{k_i}]\to\{0,1\}$, the aggregation $s_B(N_1(B),\ldots,N_m(B))$ is uniformly source-definable if and only if a globally Boolean oracle-free decoder $G$ computes $s_B$ from $B$ and the valid count codes. Either canonical code of Theorem~\ref{thm:optimal-count} may be used. If $s_B=s_{D_\rho(B)}$ depends only on depth, let $\mathcal S_i$ be the set of attained depths at which varying only count $i$ changes the slice. One legal source simultaneously attains
\[
 \min_F\delta_i(F)=\begin{cases}
 -\infty,&\mathcal S_i=\varnothing,\\
 0,&0<|\mathcal S_i|<\infty,\\
 k_i,&|\mathcal S_i|=\infty.
 \end{cases}
\]
\end{theorem}
\begin{proof}
Replace each oracle by its total Boolean count-realizing source (Lemma~\ref{lem:realize-count}) with all code parameters frozen, using Lemma~\ref{lem:oracle-substitution}. Uniform simultaneous legality preserves every earlier bound. Substitute the original budget and normalize to obtain $G$. Conversely, compose $G$ with the count producers; Theorem~\ref{thm:optimal-count} gives oracle-free code conversions.

For depth-indexed slices, use the zero code for an absent block, the fixed-depth truth-table construction of Theorem~\ref{thm:digit-normal} on finite nonempty $\mathcal S_i$ (zero elsewhere), and the full count producer on infinite $\mathcal S_i$. Inactive coordinates may be replaced by zero one at a time without changing the slice. Each producer uses only its own oracle, so composition with $G$ simultaneously attains the stated upper bounds. Nonconstancy excludes degree $-\infty$. At each infinitely active depth, fix the other blocks to witnessing counts and apply the symmetric adversary (Theorem~\ref{thm:symmetric-obstruction}) at the first-record budget. Lemma~\ref{lem:oracle-query} applies to calls to $P_i$ alone, with other Boolean leaves contributing zero query cost. The unbounded record depths force degree at least $k_i$.
\end{proof}

Joint degree (all oracle leaves assigned zero) is the maximum component degree by induction on declarations. Thus the simultaneous minima give the joint minimum; XOR of the count parities of any chosen subset realizes exactly those infinitely active blocks when depth is unbounded.

\paragraph{Examples.} Majority and parity have minimum degree $k$ at unbounded depths and zero otherwise. Fixed-modulus count predicates have degree $k$ at unbounded depths, zero if nonconstant on the finite attained depths, and $-\infty$ otherwise. Fixed-modulus readouts use modular Horner evaluation including overflow; majority finds the greatest-depth pointer $h$ with $2D_\rho(h)\le t$ by bounded search, with base-$t$ threshold digits $(0,\ldots,0,h)$ for even $t$ and $(h,\ldots,h)$ for odd $t$ (least significant digit first). Lexicographic comparison handles overflow and a finite table handles $t<2$.

Output dimension is distinct from simultaneous state and oracle degree. For a degree-$d$ matrix the direct radix counter has degree at most $d+k(k+1)/2$; Theorem~\ref{thm:optimal-count} avoids this increase for an oracle matrix by completing the conversion before inserting oracle-dependent residues.

\section{Budget-indexed symmetry: exact oracle-free cover rank}\label{sec:budget-cover}
The record-budget argument alone need not be sharp for budget-dependent
families: the numerical running maximum may not be supplied by a legal
source. We give an exact characterization in terms of oracle-free
\emph{dependent orbit covers}. The subsequent separation sections show that every positive degree occurs even with fixed numerical depth data. In particular, the characterization
uses the actual source grammar rather than assuming access to $H(B)$.

\begin{definition}[Dependent orbit cover]\label{def:orbit-cover}
Fix $k\ge1$, a strict descent $\rho$, and a set $A$ of positive budgets.
A template of length $\ell\ge0$ consists of oracle-free sources
$C_j(B,x_1,\ldots,x_{j-1})$ ($1\le j\le\ell$) and $k$ oracle-free
address sources $U_i(B,\bar x)$. Its instances at $B$ range over the
successive lower orbit addresses
\[
 x_j\in\{a_r(C_j(B,x_{<j})):0\le r<D_\rho(C_j(B,x_{<j}))\}.
\]
A length-zero template has one instance. An instance is valid when
$D_\rho(U_i(B,\bar x))<D_\rho(B)$ for every $i$. Its image is the
canonical tuple $(\can(B,U_1),\ldots,\can(B,U_k))$; invalid instances
have no image. A cover of $A$ is a fixed finite list of templates whose
images include the entire canonical $B$-grid for every $B\in A$.
No condition is imposed outside $A$. Let $\kappa_{\rho,k}(A)$ be the
least possible maximum length of such a list, setting
$\kappa_{\rho,k}(\varnothing)=-\infty$ (the empty list).
\end{definition}
A cover is not a new recursion primitive. Its finite data are ordinary
oracle-free sources. In particular, all its clocks may depend on earlier
loop addresses, but none may depend on the input oracle. The identity
$k$-grid template, with every clock equal to $B$ and $U_i=x_i$, gives
$\kappa_{\rho,k}(A)\le k$ for nonempty $A$. The invariant is monotone
under inclusion of active budget sets. The characterization does not provide an effective procedure for computing this invariant.

\begin{lemma}[Bounded search over dependent orbits]\label{lem:cover-search}
For a fixed template and any earlier globally Boolean oracle-free
predicate of its instances and frozen parameters, existential search
through its instances is an oracle-free globally Boolean source.
Finite unions of such searches are also legal. In particular, there
is an oracle-free predicate marking exactly the first valid occurrence
of each image in a finite list of templates.
\end{lemma}
\begin{proof}
Induct from the innermost loop outwards, replacing each completed child predicate $L$ by the Boolean fold with base zero, step $\operatorname{Or}(v,L(\ldots,a))$, bound one, evaluated at $C_j(B,x_{<j})$. The fold rules certify all inputs; descent induction gives existential search, including the length-zero case. Disjoin the searches of a finite list.

Order templates by list index and their instances lexicographically by lower-address depths (equal prefixes have identical next clocks). Valid images agree iff their component depths agree. Mark a valid candidate if no earlier valid instance has equal image, by the preceding search with the candidate frozen. This globally Boolean test requires no equality test on arbitrary numerical addresses.
\end{proof}

\begin{lemma}[Cover-to-count compiler]\label{lem:cover-count}
Let $A$ have an oracle-free globally Boolean membership source and let
$\mathcal T$ be a cover of $A$ of maximum length $d\ge0$. There is a legal
count-code producer for $P$ of componentwise degree at most $d$ whose
code represents $N_k^P(B)$ on $A$ and zero elsewhere. Its query addresses
and all tests determining which instances are counted are independent
of $P$. The same statement for empty $A$ uses only zero sources. More generally, the clocks, image maps and membership guard may depend on a fixed tuple of independently frozen parameters $\bar c$. If the templates cover the grid at every $(B,\bar c)$ where the guard holds, the resulting count-code producers are legal for all $(B,\bar c)$, give the count on that guard and zero otherwise, and have the same degree bound.
\end{lemma}
\begin{proof}
Conjoin the oracle-free first-occurrence marker of Lemma~\ref{lem:cover-search} with the membership guard, obtaining $M(B,\bar x)$. Use the Boolean leaves
\[
 M(B,\bar x)\land P(B,\can(B,U_1),\ldots,\can(B,U_k)).
\]
They contribute exactly $N_k^P(B)$ on the guard and zero otherwise. Marking suppresses contributions, not necessarily evaluated calls. Apply the modular forest construction of Lemma~\ref{lem:crt-sources} to these templates for each modulus pointer $\rho^{[i]}(B)$, $0\le i\le k$. The depth of each template is at most $d$ and the leaves have degree at most zero. Complete the CRT decoder and selectors of Theorem~\ref{thm:digit-normal} before inserting these residues, recovering the count for $t\ge T_k$. For $t<T_k$ use that theorem's guarded finite truth tables, of degree at most zero. Convert codes oracle-freely if needed. All parameters, including $\bar c$, remain frozen; each fold is bounded by the independent $B$ even off the guard. On its complement the contributions and returned count are zero. Query addresses and marking tests depend only on oracle-free data, including the fixed-depth branches. The empty guard uses zero sources.
\end{proof}

\begin{lemma}[Oracle-free replay of source query traces]\label{lem:trace-cover}
Let $F$ be any uniformly admissible source with a finite family of
Boolean oracle leaves $P_i$. Fix total Boolean oracle-free substitutions
$J_i(\bar p,\bar z)$ and oracle-free parameter and input sources of $B$.
In the call-by-value evaluation of $F$ with these substituted oracles,
the occurrences of calls to the original leaf $P_i$ are enumerated,
with their argument tuples, by a fixed finite list of dependent orbit
templates with oracle-free clocks and argument sources. Their lengths
are at most $\delta_i(F)$, and the list is empty if $\delta_i(F)=-\infty$.
Here an occurrence means a call in the original evaluation supplied
with replies from the substituted oracles, not an internal computation
of $J_i$ itself.
\end{lemma}
\begin{proof}
First complete every oracle-free translated declaration $G^*$ of the
original source, using Lemma~\ref{lem:oracle-substitution}. For fixed
parameters, $G^*$ computes the value of the original declaration on
that oracle interpretation. We construct templates by induction on
the original DAG, allowing its arguments and the fixed parameters to
be arbitrary earlier oracle-free sources of the enclosing loop variables.
An original $P_i$ leaf has one length-zero occurrence, with its input
argument sources as outputs; other initial leaves have none.
For composition $G(E_1,\ldots,E_s)$, concatenate the lists for each
$E_j$ and for $G$ at the translated argument values $E_j^*$.
Their maximum length is at most the maximum of the component degrees.
For $G=\SR(g,h\mid b)$ at input $(\bar u,y)$, include the list for
$g(\bar u)$. For the transition list introduce one enclosing loop with
clock $y$ and lower orbit variable $a$. Instantiate the list for $h$
at $(\bar u,a,G^*(\bar p,\bar u,a))$. The translated prefix value is
legal and already completed; it equals the previous state in the
original evaluation. The base is evaluated once and the transition
once for each such $a$, so every occurrence is accounted for. The
maximum length is at most $\max(\delta_i(g),1+\delta_i(h))$, which is
at most $\delta_i(G)$; an empty transition list stays empty. The
majorant is not evaluated and yields no occurrences. This construction
uses only finite unfolding of the original declaration DAG, not a
recursion on a source description. All translated state and argument
sources are oracle-free. The finite event list enumerates the actual
occurrences, although their grouping by template need not preserve
chronological evaluation order.
\end{proof}

\begin{theorem}[Exact budget-indexed degree vector and nonadaptive normal form]\label{thm:budget-exact}
For fixed independent Boolean oracle blocks $P_1,\ldots,P_m$ with
arities $k_i+1$, let $s_B$ be any budget-indexed family of Boolean maps
on $\prod_i[0,D_\rho(B)^{k_i}]$. Suppose the functional
$\Psi^P(B)=s_B(N_1(B),\ldots,N_m(B))$ is uniformly source-definable.
For each $i$, let $A_i$ be the set of budgets at which varying only
count $i$ can change $s_B$. Then:
\begin{enumerate}[label=(\roman*),nosep,leftmargin=2em]
\item $A_i$ has an oracle-free globally Boolean membership source.
\item The exact minimum oracle-sensitive degree of block $i$ is
\[
 \boxed{\min_F\delta_i(F)=\kappa_{\rho,k_i}(A_i).}
\]
\item One legal source simultaneously attains all these minima. Its
oracle-dependent part consists of separate count-code producers,
one per active block, followed by an oracle-free decoder. Every query
address in the resulting source can be determined independently of all
input oracle replies. Inactive count coordinates may be replaced by zero.
\end{enumerate}
In particular the exact degree depends on the active budget set, not
on the particular nonconstant symmetric slices. The statement does not
assert an algorithm deciding the cover rank or minimizing sources.
\end{theorem}
\begin{proof}
Let $G(B,\text{codes})$ be the decoder of Theorem~\ref{thm:block-factorization}, using radix $t+1$ words ($t=D_\rho(B)$).

\emph{Witnesses.} For $t>0$, search all count words by splitting each pointer into its lower-orbit case and the single top pointer $B$, using Lemma~\ref{lem:cover-search} in the finitely many branches. Valid words are at most the maximum-count word from Theorem~\ref{thm:optimized-counter} on the constant-one matrix. Increment a nonmaximum word by the fixed ripple composition of Lemma~\ref{lem:optimized-digit}. Testing $G$ on both tuples gives an oracle-free predicate for valid words $\bar n$ with $n_i<t^{k_i}$ and $s_B(\bar n)\ne s_B(\bar n+e_i)$, where $e_i$ increments count $i$. Existence is exactly activity by adjacency; at $t=0$ no block is active. This proves (i). Mark the lexicographically first witness by testing absence of a strictly earlier one. Lemma~\ref{lem:digit-selector} recovers its coordinates on the same finite branches (return $B$ for a frozen top coordinate if its branch contains the witness). These are canonical, globally $B$-bounded, zero-default sources, including when there is no witness.

\emph{Lower bound.} For any legal $F$ computing $\Psi$, apply the count-realizing substitutions of Lemma~\ref{lem:realize-count} to the selected adjacent witnesses, with oracle-free code conversions if necessary. The other blocks have identical interpretations; block $i$ marks the first $n_i$ or $n_i+1$ grid entries respectively. Zero defaults at inactive budgets still define total Boolean oracles. In the first execution every zero grid entry of block $i$ must be queried; otherwise flipping it changes the correct answer with unchanged trace. In the second execution every one must be queried, by the reverse argument. Together these cover the entire grid. This uses uniform correctness even on single-bit modifications of the count-realizing oracles.

Apply Lemma~\ref{lem:trace-cover} to both interpretations and concatenate their block-$i$ templates. Drop the budget argument of each query and use the others as image maps $U_j$. Actual grid queries at the original budget survive canonicalization; extra off-grid images cannot invalidate coverage, so numerical equality of budget addresses need not be tested. The resulting cover of $A_i$ has maximum length at most $\delta_i(F)$, excluding degree $-\infty$ when active.

\emph{Upper bound.} Choose a minimum cover for each nonempty $A_i$ (the identity grid is always a cover) and apply Lemma~\ref{lem:cover-count} with its membership source. Use zero for absent blocks. Each producer uses only its own oracle, with independent query addresses, and gives the count on $A_i$, zero elsewhere. Replacing inactive counts by zero does not change $s_B$; composition with $G$ computes $\Psi$ and simultaneously attains all minima, without further queries.
\end{proof}

\begin{corollary}[Active-set reduction and finite unions]\label{cor:active-reduction}
For a fixed $\rho$ and $k$, every oracle-free source-definable set $A$
of positive budgets occurs as the active budget set of a uniformly
definable symmetric Boolean aggregation: use parity on $A$ and zero
elsewhere. All definable aggregations with that active set have the
same minimum degree as this guarded parity. Moreover, for any two
sets of positive budgets,
\[
 \kappa_{\rho,k}(A\cup A')=
 \max\{\kappa_{\rho,k}(A),\kappa_{\rho,k}(A')\}.
\]
\end{corollary}
\begin{proof}
Guarded parity uses an oracle-free membership source and the usual
parity source. It is nonconstant at every positive active budget.
The degree assertion is Theorem~\ref{thm:budget-exact}. Monotonicity
of cover rank gives one inequality for the union; concatenating two
minimum covers gives the reverse inequality, including empty sets.
\end{proof}

\begin{corollary}[Degree bounds and exact special cases]\label{cor:budget-growth}
For a definable single-block aggregation, write $d_{\rm det}=\min_F\delta_P(F)$ over its legal deterministic sources. For its nonempty active budget set $A$, put
\[
 q(A)=\min\{d\in\{0,\ldots,k\}:\exists K<\infty\ \forall B\in A,
       \ D_\rho(B)^k\le K(H(B)+1)^d\}.
\]
Set $q(\varnothing)=-\infty$. Then $q(A)\le\kappa_{\rho,k}(A)=d_{\rm det}\le k$. The exact degree is zero if
and only if the active depths are bounded. It is $k$ if $q(A)=k$;
in particular this holds if $D_\rho(B)$ is unbounded on a subsequence
of active budgets with $H(B)=O(D_\rho(B))$. For monotone depth maps,
the depth-indexed trichotomy holds even for arbitrary budget dependence.
\end{corollary}
\begin{proof}
The adjacent-weight adversary of Theorem~\ref{thm:symmetric-obstruction}
forces $D_\rho(B)^k$ queries at every active $B$, not only at records.
Lemma~\ref{lem:oracle-query} and $H(B+c)\le H(B)+c$ imply the lower
bound on the degree; the identity cover gives the upper bound.
If active depths are bounded by a fixed $T$, finitely many length-zero
templates with $U_i=\rho^{[h_i]}(B)$ for $1\le h_i\le T$ cover every
active grid. Conversely a length-zero list has bounded cardinality.
The remaining assertions follow from the growth bound.
\end{proof}

The numerical bound $q(A)$ need not be exact (Theorem~\ref{thm:same-depth-spectrum}).

\begin{lemma}[Reindexing a grid using a legal deeper clock]\label{lem:grid-reindex}
Fix $1\le d\le k$, an integer $K\ge1$, and an oracle-free source
$C(B)$. Write $t=D_\rho(B)$ and $L=D_\rho(C(B))$. The set
\[
 A=\{B:0<t\le L,\ t^k\le K L^d\}
\]
has an oracle-free membership source and admits a cover of maximum
length $d$ with $K$ templates.
\end{lemma}
\begin{proof}
Use the $K$ trees with $d$ clocks all equal to $C(B)$. Their capacity $W=K L^d$ is tested using Lemma~\ref{lem:clock-overflow} below, independently of this lemma: for $t>0$, write $r$ for the radix-$(t+1)$ word of $W$ modulo $(t+1)^k$ and $E$ for its overflow bit. With the canonical word for $t^k$ from Theorem~\ref{thm:optimized-counter}, the membership guard is
\[
 [t>0]\land[L\ge t]\land(E\lor[r\ge t^k]).
\]
Overflow suffices because $t^k<(t+1)^k$; otherwise $r=W$. The comparison uses Lemma~\ref{lem:lex-order}, and the guard is false at $t=0$. Theorem~\ref{thm:clock-capacity}, also proved independently below, assigns images to these $K$ trees, yielding the desired cover.
\end{proof}

\begin{corollary}[Exact growth formula with an accessible envelope]\label{cor:accessible-envelope}
In the setting of Corollary~\ref{cor:budget-growth}, suppose there is
an oracle-free source $C(B)$ such that on $A$,
\[
 D_\rho(B)\le D_\rho(C(B)),\qquad
 H(B)+1\le c(D_\rho(C(B))+1)
\]
for a fixed constant $c$. Then $\kappa_{\rho,k}(A)=q(A)$.
\end{corollary}
\begin{proof}
The case $q(A)=0$ is Corollary~\ref{cor:budget-growth}. Otherwise let
$d=q(A)$ and $L=D_\rho(C(B))\ge t\ge1$ on $A$. Its defining growth
bound gives $t^k\le K_0(H(B)+1)^d\le K_0(2c L)^d$.
Take a fixed integer $K\ge K_0(2c)^d$. Lemma~\ref{lem:grid-reindex}
provides a cover of the larger guarded set and therefore of $A$.
The lower bound is Corollary~\ref{cor:budget-growth}.
\end{proof}

\section{Exact clock capacity and unary clocks}\label{sec:clock-capacity}

\begin{definition}[Dependent clock capacity]\label{def:clock-capacity}
A clock tree of length $\ell$ consists only of the clock sources $C_j$ of Definition~\ref{def:orbit-cover}, without address sources. Its capacity $V_T(B)$ is the number of its instances (leaves), with capacity one for length zero. For a finite list $\mathcal T$ put $V_{\mathcal T}(B)=\sum_{T\in\mathcal T}V_T(B)$. Define $\lambda_{\rho,k}(A)$ as the least maximum length of a finite list satisfying $V_{\mathcal T}(B)\ge D_\rho(B)^k$ for every $B\in A$, and set $\lambda_{\rho,k}(\varnothing)=-\infty$.
\end{definition}

\begin{lemma}[Overflow-aware counting of dependent clock instances]\label{lem:clock-overflow}
Fix a finite list of dependent clock trees and globally Boolean oracle-free leaf predicates, possibly with additional frozen parameters. For $t=D_\rho(B)>0$ and fixed $h\ge1$, there are oracle-free $B$-bounded radix-$(t+1)$ digit sources and a globally Boolean overflow source encoding respectively the marked-leaf count modulo $(t+1)^h$ and the predicate that this count is at least $(t+1)^h$. There is no upper bound hypothesis on clock depths or the number of leaves.
\end{lemma}
\begin{proof}
Apply the dependent-clock digit-prefix construction in the proof of Theorem~\ref{thm:optimized-counter} with fixed width $h$, retaining the overflow fold at each level and the overflow rule for finite sums. The construction imposes no restriction on the completed clocks or the leaf counts, uses only the frozen $B$ (or one for the flag) as majorant, and is oracle-free under the present hypotheses. Additional parameters are frozen throughout.
\end{proof}

\begin{theorem}[Exact clock-capacity characterization]\label{thm:clock-capacity}
For every strict descent, $k\ge1$ and set $A$ of positive budgets,
\[
\boxed{\kappa_{\rho,k}(A)=\lambda_{\rho,k}(A).}
\]
Thus in the exact degree theorem, only the number of accessible dependent clock instances matters: the existence of source-legal address maps imposes no further obstruction. No membership source for $A$ is needed for this identity. The leaf-ranking construction also works for a fixed forest with extra independently frozen numerical parameters: it covers the grid on every parameter tuple for which the capacity inequality holds.
\end{theorem}
\begin{proof}
Forgetting the address maps of a cover gives the capacity inequality, since one instance contributes at most one grid point. Conversely take a finite clock list satisfying that inequality. Order its leaves by template index and then lexicographically by lower-address depths as in Lemma~\ref{lem:cover-search}. At a frozen candidate leaf let $R$ be the number of preceding leaves. This is a count of the same dependent clock list with oracle-free predicates: earlier templates contribute all leaves, later templates none, and the current template contributes exactly lexicographically earlier tuples. Lemma~\ref{lem:clock-overflow} with $h=k$ supplies the digits of $R$ modulo $(t+1)^k$ and its overflow bit. Compute the rank of each canonical lower $B$-grid tuple by the fixed-arity counter applied to the predicate of being lexicographically earlier than that tuple. Its rank is less than $t^k<(t+1)^k$. Compare its word with the word for $R$ and require no overflow. At most one canonical tuple satisfies this Boolean predicate. Use Lemma~\ref{lem:digit-selector} to select each coordinate, defaulting to zero if no tuple matches. These are total oracle-free address sources with earlier $B$ majorants. On every active budget the first $t^k$ leaves are assigned the $t^k$ distinct grid tuples, so the resulting templates constitute a cover of unchanged maximum length. In the parameterized version all leaf comparisons are made at the same frozen parameter tuple; the overflow counter and the digit selectors retain the earlier $B$-bound on arbitrary independent inputs. Hence no admissibility argument uses the capacity inequality, which is needed only for coverage. Empty sets follow from the conventions.
\end{proof}

\begin{lemma}[Selection of accessible clock maxima]\label{lem:clock-argmax}
Given a fixed finite forest of dependent oracle-free clocks, a legal oracle-free unary source $C(B)$ has depth equal to the maximum of $D_\rho(B)$ and the depths of all clocks at their accessible prefixes, for every $B$. No numerical maximum or unrestricted numerical selector is required.
\end{lemma}
\begin{proof}
For each clock occurrence type $U(B,\bar x)$ on its preceding prefix tree, use bounded search (Lemma~\ref{lem:cover-search}) to mark the lexicographically first prefix maximizing $D_\rho(U)$. Include the length-zero family $B$. Determine existence separately. Recover the marked prefix successively: with already recovered coordinates frozen, let $K$ be the next prefix clock. On its lower orbit mark $a$ if suffix search finds a marked completion at $a$; select the payload $a$ by the one-loop rule of Lemma~\ref{lem:digit-selector} with bound $K$. Uniqueness ensures the actual address is recovered (including zero), and the all-input bound does not require the frozen coordinates to be valid. Complete this selection before computing the next clock. Evaluating $U$ on the recovered prefix gives a unary candidate with the desired depth for each nonempty family.

To suppress empty families and compare unary candidates $f(B),g(B)$, freeze $B$ and use a fold on the Boolean selection flag with base $f(B)$, constant positive step $g(B)$ and earlier bound $S^c(B)$, for a common additive constant from Lemma~\ref{lem:oracle-query}. This is selection between functions of the same input, not between independent unbounded numbers. Replace empty families by $B$ and compare remaining candidates by depth. The result is a legal unary maximizer.
\end{proof}

\begin{theorem}[Exact unary-clock characterization in the minimal basis]\label{thm:unary-clock}
For every strict descent and every nonempty set $A$ of positive budgets,
\[
 \boxed{\lambda_{\rho,k}(A)=\min\left\{e\in\{0,\ldots,k\}:\begin{array}{l}\exists C,K\ \forall B\in A,\\ D_\rho(B)^k\le K D_\rho(C(B))^e,\\ D_\rho(C(B))\ge D_\rho(B)\end{array}\right\}.}
\]
Here $C$ ranges over oracle-free unary sources in the original minimal basis and $K$ over positive integers. Thus all dependent-clock and address-map optimization reduces to the depth of a single accessible unary clock, even without additional primitives or a membership source for $A$.
\end{theorem}
\begin{proof}
If the displayed inequality holds, $K$ copies of the independent $e$-clock tree with all clocks $C(B)$ witness capacity (length zero if $e=0$). Conversely, take a capacity-witnessing list of $m$ trees of length at most $e$. Lemma~\ref{lem:clock-argmax} supplies a unary clock with depth $L$ dominating every accessible clock depth and $t=D_\rho(B)$. On $A$, $L\ge t\ge1$, so each tree has at most $L^e$ leaves and $t^k\le mL^e$. This proves both inequalities. The construction may use expensive oracle-free searches; it does not bound their cost.
\end{proof}

\section{Identical-grid separations: inaccessible clocks}\label{sec:clock-separation}
The numerical lower bound of Corollary~\ref{cor:budget-growth} is not
always sharp, even for polynomial-time computable descents. In fact,
the entire depth map and the active set together fail to determine the
minimum oracle degree. We prove a spectrum of separations with the
same numerical depth data, using locality of raw source evaluation.

\subsection{Raw evaluation and protection of stages}
\begin{lemma}[Raw evaluation under a global depth cap]\label{lem:raw-cap}
Fix a syntactically well-formed source DAG $F$ over the minimal basis
and Boolean oracle leaves (also fresh Boolean coin leaves, when present). Interpret it by the evaluator of
Section~\ref{sec:oracle-degree} along any strict descent $\sigma$ with
$\sup_y D_\sigma(y)\le L$. Admissibility of its declared majorants for
$\sigma$ is not required: they are not evaluated. Then there are
constants $a_F,b_F\ge1$ independent of $\sigma,L$, inputs and oracle
replies such that the total number of successor applications and
external descent applications is at most $a_F(L+1)^{b_F}$. For any
oracle block $i$ with $\delta_i(F)=e\ge0$, its query count is at most
$c_F(L+1)^e$ for a source-dependent constant $c_F$; degree $-\infty$
gives zero queries.
\end{lemma}
\begin{proof}
The raw evaluator is total, by induction on declarations and strict
descent of each recursion clock. For composition, both operation and
query counts add over argument and outer evaluations. A fold evaluates
its base once and its transition at most $L$ times; enumerating its
clock orbit takes at most $L$ external descent applications. Thus its
operation bound is the sum of the base bound, $L$ times the transition
bound and $L$ (a constant multiple is equally sufficient). All leaves
have constant operation cost. Induction on the finite DAG gives a
polynomial in $L+1$. The corresponding query recurrence has no extra
$L$ term, since orbit enumeration does not call an input oracle. The
maximum rule for composition and the rule $1+\delta_i(h)$ for the
transition of a fold give the stated exponent by induction. Ignoring
the majorant can only reduce the syntactic upper bound on the exponent.
\end{proof}

\begin{lemma}[Locality by successor reach]\label{lem:successor-locality}
Let $I$ be a finite union of integer intervals containing $0,1$ and the
input coordinates, and let $\sigma$ be a strict descent such that
$\sigma(I)\subseteq I$ and $\sigma(y)=0$ for $y\notin I$. For an integer
$M\ge0$ put
\[
 I^{+M}=\{x+h:x\in I,\ 0\le h\le M\}.
\]
Suppose a raw evaluation along $\sigma$ uses at most $M$ successor
applications. Every generated numerical value, including intermediate
states, orbit addresses and oracle arguments, belongs to $I^{+M}$.
If another strict descent $\rho$ agrees with $\sigma$ on $I^{+M}$,
then its evaluation on the same inputs and with the same Boolean
oracles has exactly the same trace and output.
\end{lemma}
\begin{proof}
After $h$ successor applications all available values lie in $I^{+h}$.
Zero, Boolean replies and projections preserve this property, as do
parameter passing and returning previously computed values. Successor
extends the set by at most one. Every external descent application
returns an element of $I$, either by closure or by the zero rule.
This accounts also for implicit descent applications during clock
enumeration. Induction on the primitive evaluation events proves the
first assertion. The second follows by induction on the same trace:
every descent query is answered identically, Boolean oracles are the
same functions, and all other operations are determined by the syntax.
The clock orbits, transition inputs and outputs therefore coincide.
\end{proof}

We use the following consequence repeatedly: if a descent-closed finite union of intervals $I_n$ containing $0,1$ and the inputs has depth cap $L_n$ and its right expansion $I_n^{+R_n}$ contains no omitted address with nonzero parent, with $R_n/(L_n+1)^a\to\infty$ for every fixed $a$, the auxiliary descent restricted to $I_n$ gives identical traces for every fixed source eventually, also on every coin stream. Indeed Lemmas~\ref{lem:raw-cap} and~\ref{lem:successor-locality} bound the primitive events by a fixed polynomial in $L_n+1$ and keep all outputs in that expansion. In particular degree-$e$ query counts are $O_F((L_n+1)^e)$.

\begin{lemma}[Uniform stage protection]\label{lem:stage-protection}
Fix the following explicit binary encoding of source DAGs over the minimal basis (allowing fresh Boolean coins). Use fixed three-bit tags for zero, successor, projection, composition, recursion and coin; encode every nonnegative integer $j$ in a record by $1^j0$. The initial integer gives the number of declarations, and each record gives the tag, its arity and the required fields: projection index, outer reference and explicit ordered argument-reference list for composition (with its length), or the three earlier references for recursion. The last declaration is the output. Primitive arities are checked against the grammar; a coin returns a fresh fair Boolean value. Syntactic validation checks record lengths, positive arities, backward references, component arities and unary output, without checking admissibility. Every finite source has such an encoding. A word of length at most $n$ has at most $n$ declarations, arities at most $n$ and at most $n$ argument references in any composition; parsing and validation take polynomial time in $n$. Fix $n\ge1$ and let $\mathcal F_n$ be any subset of the well-formed unary oracle-free DAGs of encoding length at most $n$. Suppose a provisional strict descent $\sigma$ has global depth cap $L\ge1$. For evaluations at a positive budget $B$, set
\[
 U=4(n+2)(L+1),\qquad J=U^{n+1},\qquad M=2^{n+2}U^{n+2}.
\]
Then the following statements hold without testing semantic admissibility.
\begin{enumerate}[label=(\roman*),nosep,leftmargin=2em]
\item Each raw execution uses at most $J$ invocation entries, primitive evaluations and orbit-enumeration descent events in total, in particular at most $J$ coins. All numerical values visited by the execution, and all addresses on its final output orbit, are at most $B+J$.
\item For deterministic sources, the union of the visited sets augmented by the respective final output orbits contains at most $M$ addresses. If a final descent agrees with $\sigma$ at all addresses in this union, it preserves all protected executions and their output depths. It suffices that the current-stage changes avoid the union and that all future-stage changes are above $B+J$.
\item For possibly randomized sources, let $\rho$ be a final strict descent and let $Z$ contain every address at which $\rho$ and $\sigma$ disagree. With the same coin stream in both evaluations, for each $F\in\mathcal F_n$ the probability of unequal traces is at most
\[
 \Pr_\sigma(V_F\cap Z\ne\varnothing),
\]
where $V_F$ is the set of addresses visited in the provisional run. The same bound protects the final output depth if $V_F$ is augmented by its output orbit. If the two depth maps agree at every visited address outside an exceptional event, all visited depths also agree outside that event. Future-stage changes above $B+J$ do not contribute to any of these exceptional events.
\item If $z_1,\ldots,z_h$ are distinct addresses, $h\ge1$, some $z_j$ satisfies
\[
 \sum_{F\in\mathcal F_n}\Pr_\sigma(z_j\in V_F)\le M/h.
\]
Relative to access to $\sigma$ (in particular, an effective provisional stage table), these probabilities are computed exactly by enumerating the $2^J$ coin words for each DAG. If $I$ is descent-closed under $\sigma$, contains $0,1,B$, and $\sigma$ is zero outside $I$, then $V_F\subseteq I^{+J}$ on every stream by Lemma~\ref{lem:successor-locality}.
\end{enumerate}
\end{lemma}
\begin{proof}
By Lemma~\ref{lem:raw-cap} raw evaluation terminates. With earlier event counts bounded by $T\ge1$, composition costs at most $1+(n+1)T$ and a fold at most $1+(L+1)T+L$, including invocation entries and orbit enumeration. Leaves cost at most two. Both recurrences are bounded by $UT$, and at most $n$ nodes occur, so $J$ bounds every trace, including coin consumption. The explicit syntax excludes implicit repetition and compressed numerals. Only successor raises the maximum numerical value, by one; hence values and the output orbit are bounded by $B+J$. There are at most $J+L+4\le U^{n+2}$ distinct values in an augmented trace (including inputs, zero and one). Fewer than $2^{n+1}$ syntax strings give the bound $M$ in (ii).

Couple by the same sequential coin word. Until a provisional descent argument is changed, induction on events gives identical queries, clock orbits, arguments, replies and coin consumption; agreement on the final orbit preserves its length. Changes above $B+J$ are irrelevant. This proves (ii),(iii), including visited-depth agreement when depths agree at all visited addresses. The sum of visit indicators over any $h$ distinct addresses is at most the distinct-value bound. Sum expectations over the DAGs and average over those addresses to obtain (iv). Enumeration of $2^J$ coin words is exact, with unused suffixes included. The final containment is Lemma~\ref{lem:successor-locality} with the event bound.
\end{proof}

\begin{theorem}[Local-reach envelope criterion]\label{thm:local-envelope}
Fix $k\ge1$ and a strict descent $\rho$. For each positive budget $B$, let $E_0(B)$ consist of $0,1$ and the $\rho$-orbit of $B$. Inductively let $E_{j+1}(B)$ be the union of the $\rho$-orbits of all elements of $E_j(B)$ and all their numerical successors. These finite sets are descent-closed. Let $A$ be a nonempty set of positive budgets and choose integers $R(B)\ge0$ on $A$. Put $L(B)=\max_{x\in E_{R(B)}(B)}D_\rho(x)$ and
\[
 q_{\rm loc}(A)=\min\{e\in\{0,\ldots,k\}:\exists K\ \forall B\in A,\ D_\rho(B)^k\le K(L(B)+1)^e\}.
\]
Suppose that, for every fixed integer $a\ge1$, $R(B)/(L(B)+1)^a\to\infty$ along $B\in A$ with $D_\rho(B)\to\infty$. Then $q_{\rm loc}(A)\le\lambda_{\rho,k}(A)$. If, in addition, there is a fixed finite collection of legal unary clock sources $C_j$ such that
\[
 L(B)+1\le c\bigl(1+\max_j D_\rho(C_j(B))\bigr)\quad(B\in A)
\]
for a fixed constant $c$, equality holds. In particular, if the latter clocks are fixed words in successor and descent applied to $B$ or a numeral, the criterion involves only numerical local reach and finitely many fixed paths, without optimization over source syntax. Under these hypotheses, every deterministically definable symmetric Boolean aggregation with active set $A$ also has minimum bounded-error randomized degree $q_{\rm loc}(A)$.
\end{theorem}
\begin{proof}
Fix a source $F$. For each $B\in A$, define an auxiliary descent equal to $\rho$ on $E_{R(B)}(B)$ and zero elsewhere. Its global depth cap is $L(B)\ge1$. By Lemma~\ref{lem:raw-cap}, every raw execution of $F$ at $B$ has at most $a_F(L(B)+1)^{b_F}$ primitive events. For all sufficiently large active depths this is at most $R(B)$. Inductively, after $j$ successor events every numerical value lies in $E_j(B)$, since the current set is descent-closed and contains the Boolean replies and initial values. Therefore the raw auxiliary execution never leaves $E_{R(B)}(B)$, and its entire trace agrees with the original descent. This uses no admissibility under the auxiliary descent. A degree-$e$ source consequently makes at most $c_F(L(B)+1)^e$ queries on all sufficiently large active depths, uniformly in Boolean replies and fresh Boolean coins.

Given any capacity-witnessing list of maximum length $e$, make a legal source that queries a Boolean oracle once per leaf (e.g. at the fixed tuple $(B,0,\ldots,0)$), using Boolean XOR folds of earlier bound one and the supplied clocks. Its degree is at most $e$, and its query count is the list capacity, irrespective of replies. The preceding query cap gives $D_\rho(B)^k\le c_F(L(B)+1)^e$ at large active depths; absorb bounded active depths into the constant. This proves $q_{\rm loc}\le\lambda$. Conversely, if $q_{\rm loc}=0$ the active depths are bounded and a length-zero list suffices. For positive $q=q_{\rm loc}$, on sufficiently large active depths the maximum clock depth $M(B)=\max_jD_\rho(C_j(B))$ is positive and $t^k\le K' M(B)^q$. Use sufficiently many copies of the independent $q$-clock tree for each $C_j$. Their total capacity is at least $K'M(B)^q$, without numerical maximum being a source. Add length-zero templates for the bounded remaining depths. Thus $\lambda\le q$.

Finally, choose adjacent counts with different outputs. Coupling an oracle of one of these counts with each of its eligible one-bit modifications forces query probability at least $1/3$ at every eligible coordinate. One of the two weights has at least $t^k/2$ eligible coordinates, so the expected query count is at least $t^k/6$ on some oracle at each active budget. The uniform raw cap holds for all coin streams, so every bounded-error source has degree at least $q_{\rm loc}$. The deterministic optimum supplies the upper bound. The condition on $R$ can equivalently be imposed only at sufficiently large active depths; no effectivity of $R$ is needed.
\end{proof}

\subsection{The common-depth deterministic spectrum}
\begin{theorem}[One depth map and identical active grids, all minimum degrees]\label{thm:same-depth-spectrum}
There exist a single unbounded depth map $D$, an infinite set $A$ of
positive budgets, and strict descents $\rho_r$ indexed by
$r\in(\mathbb Q\cap[1,\infty))\cup\{\infty\}$, all computable in time
polynomial in binary input length, with the following properties.
\begin{enumerate}[label=(\roman*),nosep,leftmargin=2em]
\item $D_{\rho_r}=D$ for every $r$. The same source expression
$[D(B)>1]\land[D(B)=D(S(B))]$ defines $A$ in each algebra. Moreover, for every $B\in A$ and $m\ge0$, the address $\rho_r^{[m]}(B)$ is independent of $r$.
\item For every $k\ge1$, the numerical exponent of $A$ is $q(A)=1$.
\item For every $k\ge1$ the exact cover rank, and hence the minimum
oracle degree of every uniformly definable symmetric Boolean
aggregation with active set $A$, is
\[
 \boxed{\kappa_{\rho_r,k}(A)=
 \begin{cases}
 \lceil k/r\rceil,&r<\infty,\\
 1,&r=\infty.
 \end{cases}}
\]
\end{enumerate}
In particular for each fixed $k$ every positive minimum degree is
attained while keeping both the entire depth map, the active set and all active budget orbits
unchanged. For $r=1$ the gap $\kappa_{\rho_1,k}(A)-q(A)=k-1$ is
maximal and unbounded as arity increases.
\end{theorem}
\begin{proof}
\emph{Common depth layout.} Enumerate the rationals $r_j=p_j/q_j\ge1$
without repetitions by increasing numerator $p_j$ and then denominator,
using reduced positive fractions; $j\ge1$ and $p_j\le j+1$.
Construct disjoint finite stages in increasing numerical order. Start
with $E_0=1$, $t_1=3$ and set $\rho(1)=0$. Stage $n$ uses target depth
$t=t_n$ and gap length $g_n=2^t$. Each new interval is preceded by
exactly $g_n$ unused positive addresses. All unused addresses have
parent zero. At stage $n$ first place one interval for each $j=1,\ldots,n$
with height $h_j=\lceil t^{r_j}\rceil$, and one more with height
$h_\infty=2^t$. All heights are at least $t$. An interval of height $h$
starts at an address $a$ and has $h+2$ addresses, with the following
parent assignments (the same in all descents):
\[
\begin{array}{c|c|c}
\text{address}&\text{parent}&\text{depth}\\ \hline
 a&0&1\\
 a+i\ (1\le i<h)&a+i-1&i+1\\
 s=a+h&a+t-3&t-1\\
 s+1&a+h-1&h+1
\end{array}
\]
Call $s$ its satellite and $s+1$ its high clock. Finally, after another
$g_n$ unused addresses, place a local interval starting at $b$, of
length $t+1$. Assign parent zero at $b$, parent $b+i-1$ at $b+i$
for $1\le i\le t-1$, and parent $b+t-2$ at $b+t$. Its last two
addresses $B_n=b+t-1$ and $B_n+1=b+t$ have depth $t$. Set
$E_n=B_n+1$ and $t_{n+1}=2+\max_j h_j'$, where the maximum is over
all interval heights $h_j'=h_j+1$ at this stage, including the
$\infty$ interval (and hence exceeds $t$). Thus every previous stage
has depth strictly below $t_n$ and $t_n\to\infty$.

In $\rho_{r_j}$, at every stage $n\ge j$, change only the parent of
$B_n+1$ to the satellite of interval $j$ at that stage. At stages $n<j$
leave the local parent unchanged. In $\rho_\infty$ change this parent
to the satellite of the $\infty$ interval at every stage. All parents
are strictly smaller than their positive arguments. The changed
parent always has depth $t-1$. Induction on numerical addresses now
proves that the displayed depths, including those of the local
interval and all gaps, are independent of $r$. The whole orbit of $B_n$ remains in its common local interval (and zero), since only $B_n+1$ is redirected. The only adjacent equal
positive depths greater than one are at $(B_n,B_n+1)$: the chain depths
increase, the satellite drops to $t-1<h$, the high clock rises to $h+1$,
and gaps have depth one. Therefore the source expression in (i),
implemented using Lemma~\ref{lem:compare} and the numeral $1$, defines
exactly $A=\{B_n:n\ge1\}$. This set has unbounded active depths.

\emph{Binary computability.} The layout can be located by generating
stages from left to right and comparing interval endpoints with the
input $x$. For $x>1$ of binary length $m$, once $t_n\ge m$ and
$x>E_{n-1}$, the next gap of length $2^{t_n}$ contains $x$ and its
parent is zero. This test precedes constructing the gap or its
intervals. Otherwise $t_n<m$ and $n\le t_n$. The first $n$ reduced
fractions can be enumerated in polynomial time in $m$ (their numerators
are at most $n+1$). Each height is computed exactly as the least integer
$h$ with $h^{q_j}\ge t_n^{p_j}$, by binary search and integer powering.
The intermediate bit lengths are polynomial in $m$; the height $2^{t_n}$
and all stage endpoints likewise have polynomial bit length.
There are at most $m$ such stages and polynomially many intervals per
stage. The indicated parent is determined by comparisons and binary
arithmetic, with the selected index $j$ fixed for each descent.
These are algorithms for the external descent, not extra primitives
of the minimal basis. The common depth map can be computed by the same
layout search.

\emph{Numerical exponent and upper bounds.} At $B_n$ the running depth
maximum $H(B_n)$ is at least $2^{t_n}$. For any fixed $k$, the quotient
$t_n^k/(H(B_n)+1)$ is bounded, whereas $t_n^k$ is unbounded. Hence
$q(A)=1$. On all stages $n\ge j$ the legal clock $C(B)=S(\rho_{r_j}(S(B)))$
has depth $L=h_j+1\ge t_n^{r_j}\ge t_n$. Set $d=\lceil k/r_j\rceil$.
Then $L^d\ge t_n^k$. Lemma~\ref{lem:grid-reindex} covers these active
budgets in degree at most $d$. The finitely many earlier budgets
have a length-zero cover by Corollary~\ref{cor:budget-growth}; the
finite-union rule of Corollary~\ref{cor:active-reduction} combines
these covers. For $r=\infty$, the same clock has depth $2^{t_n}+1$,
so $L\ge t_n^k$ for all sufficiently large $n$. Finite exceptions
are again covered with length zero. This proves the claimed upper
bounds, and $q(A)=1$ already gives the lower bound for $r=\infty$.

\emph{Lower bound for finite $r=r_j$.} For $n\ge j$ retain $I_n=[0,E_{n-1}]$ together with the selected and local intervals. The parent assignments make it descent-closed, of cap $L_n=\lceil t_n^r\rceil+1$. With $R_n=\lfloor 2^{t_n}/2\rfloor$, its expansion meets no omitted interval; added gap addresses have parent zero. Hence $E_{R_n}(B_n)\subseteq I_n^{+R_n}$ by descent closure and the definition of successor reach. The word $S\rho S$ reaches depth $L_n$ with two successors, so the reach maximum is exactly $L_n$. The superpolynomial-radius condition of Theorem~\ref{thm:local-envelope} holds, since $R_n$ is exponential and $L_n=O(t_n^r)$. The local exponent is $\lceil k/r\rceil$, witnessed by $S\rho S$ (include $B$ for earlier exceptions). Taking $r=k/d$ realizes all $d=1,\ldots,k$.
\end{proof}

\section{Robustness, randomization and classical complexity}\label{sec:robust-spectrum}
\subsection{Bounded-displacement robustness and randomized lower bounds}
\begin{definition}[Bounded-displacement basis extension]
A descent-independent numerical primitive $f$ of positive arity is of bounded displacement if some constant $c_f$ satisfies: for every input $\bar x$, either $f(\bar x)\le c_f$ or $|f(\bar x)-x_i|\le c_f$ for some coordinate $i$. Additional primitives are total and oracle-free. A source may use finitely many of them; all other source and admissibility rules remain unchanged.
\end{definition}
\begin{theorem}[Basis-robust identical-grid spectrum]\label{thm:robust-spectrum}
The exact minimum oracle degree of every uniformly definable symmetric Boolean aggregation with active set $A$ from Theorem~\ref{thm:same-depth-spectrum} remains $\lceil k/r\rceil$ for finite $r$ and one for $r=\infty$, after adjoining any collection of bounded-displacement primitives. This includes predecessor, numerical minimum and maximum, unrestricted numerical selectors, and arbitrary descent-independent Boolean tests. The assertion is about source degree, not bit-time complexity of the additional primitives.
\end{theorem}
\begin{proof}
For any fixed enlarged source, include its finitely many additional primitive calls in the operation bound of Lemma~\ref{lem:raw-cap}, at unit cost for this count. Each leaf still has constant operation cost, and the recurrence gives the same polynomial bound and oracle-query exponent. Let $c\ge1$ dominate all displacement constants. Along the auxiliary descent $\sigma_n$ of the identical-grid construction, after $m$ primitive events all available values lie within distance $c(m+1)$ of $I_n$ (intersected with $\mathbb N$): small constants are close to zero, displaced outputs extend the current radius by at most $c$, and every descent application lands in $I_n$. The bidirectional expansion is harmless because each omitted interval is separated from the retained intervals on either side by gaps of length at least $2^{t_n}$. For large $n$ the polynomial event bound times $c$ is less than the gap length. Agreement and trace induction therefore give the same degree lower bound $re\ge k$ for finite $r$. For $r=\infty$, nonconstancy and unbounded active depths exclude degree zero by a constant query bound. To obtain the upper bound for an arbitrary enlarged-source-definable symmetric functional, the proof of Theorem~\ref{thm:budget-exact} applies verbatim with the enlarged basis: oracle-free leaves are fixed under substitution, add no trace templates, and all counter and selection primitives remain available. The original cover supplies the same upper bound. This proves invariance under the extension.
\end{proof}

\begin{theorem}[Bounded-error randomized identical-grid spectrum]\label{thm:random-spectrum}
Extend the source grammar by a fair Boolean coin leaf of positive arity, ignoring its inputs, of oracle degree $-\infty$. Each evaluation draws an independent fair bit. Require majorants uniformly over all input oracles and coin streams, and error at most $1/3$ at every input and oracle. Here and below $d_{\rm rand}$ is the least degree among legal sources satisfying this error bound for the specified aggregation. For the descents and active set of Theorem~\ref{thm:same-depth-spectrum}, every deterministically source-definable symmetric Boolean aggregation with active set $A$ has minimum randomized oracle degree $\lceil k/r\rceil$ for finite $r$ and one for $r=\infty$. The same lower bound holds with the bounded-displacement basis extension.
\end{theorem}
\begin{proof}
At a fixed active budget let $N=t^k$ and take adjacent weights $i,i+1$ at which the symmetric slice differs. Choose as the base one grid oracle of weight $i$ or $i+1$ with at least $N/2$ eligible coordinates to flip to the other weight (the number is $N-i$ or $i+1$). For each eligible coordinate couple the executions on the base oracle and on its single-bit modification with the same coin stream. Their outputs must differ with probability at least $1/3$ by the error guarantee and union bound. Identical replies give identical traces until that coordinate is queried; hence each eligible coordinate is queried on the base with probability at least $1/3$. Summing shows expected query count at least $N/6$, and the worst-case count is at least this large. Coin leaves yield only zero or one and add no oracle calls. Raw-cap and locality bounds hold uniformly for every coin stream, since their proof uses only finite syntax and primitive-event bounds. Thus on the constructed family the worst-case query count is $O(t^{re})$ for finite $r$, forcing $re\ge k$. For $r=\infty$, degree zero gives a constant query bound. Deterministic sources from the original degree theorem attain the lower bounds. No claim is made here about all randomized sources on arbitrary descents.
\end{proof}

\begin{theorem}[Randomized bounds on arbitrary descents]\label{thm:random-growth}
For any strict descent and deterministically source-definable single-block symmetric Boolean aggregation with nonempty active set $A$, under the convention of Theorem~\ref{thm:random-spectrum},
\[
 q(A)\le d_{\rm rand}\le\kappa_{\rho,k}(A).
\]
In particular, randomization does not reduce degree whenever $q(A)=\kappa_{\rho,k}(A)$, including the accessible-envelope cases, bounded active depths, and the depth-indexed trichotomy. For an empty active set both degrees are $-\infty$.
\end{theorem}
\begin{proof}
The adjacent-weight coupling in Theorem~\ref{thm:random-spectrum} does not use a special descent: at each active budget some oracle has expected query count at least $t^k/6$. The additive-maximum and uniform query-bound inductions of Lemma~\ref{lem:oracle-query} hold pathwise with the same constants for fresh Boolean coins, which have bounded numerical outputs and zero input-oracle query cost. Uniform admissibility supplies the same majorant inequalities. Thus degree $e\ge0$ implies $t^k/6\le C(H(B+c)+1)^e$ for every $B\in A$. Since $H(B+c)\le H(B)+c$, this forces $q(A)\le e$. A degree $-\infty$ source has oracle-independent output distribution and cannot approximate two different answers with error at most $1/3$. The deterministic optimal source supplies the upper bound. The stated cases follow from Corollaries~\ref{cor:budget-growth}, \ref{cor:accessible-envelope} and the first-record argument.
\end{proof}

For a fixed finite vector of frozen random bits, substituting each possible seed and taking the finite Boolean majority derandomizes the source without increasing degree; uniform legality is preserved. This does not apply to an unbounded stream of fresh coins.

\subsection{Randomized advantage by hidden-clock discovery}
\begin{theorem}[Randomized degree separations with identical active grids]\label{thm:random-gap}
For every rational $p\ge1$ and rational $r\ge p$ or $r=\infty$, there are strict descents $\eta_{p,r},\theta_{p,r}$, both computable in time polynomial in binary input length, with the same entire depth map $D$, the same oracle-free definable active set $A_{p,r}$ of unbounded depths, and the same full orbit at every active budget. They are chosen independently of $k$. For every deterministically definable single-block symmetric Boolean aggregation with active set $A_{p,r}$, in its respective algebra, the minimum degrees are
\[
 \begin{array}{c|cc}
 &d_{\rm det}&d_{\rm rand}\\ \hline
 \eta_{p,r} & \lceil k/p\rceil &\lceil k/r\rceil\quad(r<\infty),\quad 1\quad(r=\infty)\\
 \theta_{p,r} & \lceil k/p\rceil & \lceil k/p\rceil
 \end{array}
\]
under the fresh-coin, uniform-majorant, bounded-error convention. Thus even the entire depth map, the active query grids and the deterministic minimum degree together do not determine the randomized minimum degree. The case $p=1,r=\infty$ realizes the maximal positive degree gap $k-1$ for every arity on one descent.
\end{theorem}
\begin{proof}
Fix $p,r$, put $V(t)=\lceil t^p\rceil$, and put $L(t)=\lceil t^r\rceil$ for finite $r$, and $L(t)=2^t$ otherwise. Choose a fixed computable integer $t_*\ge4$ large enough that $L(t)\le2^t$ for all $t\ge t_*$. We arrange $\eta(1)=\theta(1)=0$ and $\eta(y),\theta(y)\le y-2$ for $y\ge2$. Use the explicit encoding of Lemma~\ref{lem:stage-protection} for well-formed unary oracle-free source DAGs (numerals are compositions). At stage $n$ protect every such syntax DAG of encoding length at most $n$, ignoring semantic admissibility. Every legal unary source appears at all sufficiently late stages.

\emph{Padding and uniform event budget.} Write $t=t_n=\max(t_*,2^{10(n+\lceil p\rceil+3)},L(t_{n-1})+2)$, with the last term replaced by $2$ at the first stage. Let $m_n=2^{4t_n}$, $a_n=2^{m_n}$ and $E_n=a_n+2^{3t_n}$. Stage $n$ occupies a subinterval of $[a_n,E_n]$; all unassigned addresses have parent zero. These padded intervals are disjoint, and previous finalized depths are strictly below $t_n$.

Apply Lemma~\ref{lem:stage-protection} with $L=V(t)+1$ to the deterministic DAGs of length at most $n$. Its constants are $U=4(n+2)(V(t)+2)$, $J=U^{n+1}$ and $M=2^{n+2}U^{n+2}$. In particular $M<2^{t-2}$: since $V(t)+2\le2t^p$, the logarithm of $M$ is at most $(n+2)(4+\log_2(n+2)+p\log_2 t)<(\log_2 t)^3<t-2$, by the choice of $t_n$. The event bound is independent of the numerical stage locations and does not rely on admissibility.

\emph{Provisional tree for $\eta_{p,r}$.} Lay out $2^t$ leaf blocks and a complete binary tree of height $t$, placing vertices in increasing order from leaves to root. In each leaf block reserve the $L(t)-1$ addresses $a,a+2,\ldots,a+2(L(t)-2)$, followed by its leaf vertex $v=a+2(L(t)-1)$ and candidate clock $v+1$. All have parent zero provisionally. After the leaf blocks place a safe vertex $v_*$ of depth one, separated from the leaves by $2^t$ unassigned addresses. Each nonroot internal vertex $v$ has parent zero, with the two following addresses $v+1,v+2$ assigned parents equal to its left and right child vertices. Every child has depth one. Before the root, insert a visible chain of length $V(t)$ with even-spaced addresses, each noninitial address pointing two steps back and the initial one pointing to zero. Write $v_{\rm vis}$ for its top. At the root, use the $t$ addresses $b,b+2,\ldots,b+2(t-1)=B_n$ with parent zero at $b$ and previous chain address at every other element. Give $B_n+1,B_n+2$ the two child vertices as parents, and set the parent of $B_n+3$ to $v_{\rm vis}$. All children lie below their parent's block. Except for the larger gap before $v_*$, separate blocks by three or more unassigned addresses, using exactly three when no larger gap is specified. The root has depth $t$, its two branch satellites have depth two, and $B_n+3$ has depth $V(t)+1$. All assignments satisfy the two-step decrease condition. The layout length, including the visible chain and the final gap, is at most $2^t(2L(t)+14)+2V(t)+2t+20<2^{3t}-2^{t-2}$ for $t\ge16$ (as $V(t)\le L(t)\le2^t$ and the stage cutoff ensures $t\ge16$). Temporarily set every address beyond the provisional layout to parent zero, keeping all preceding finalized stages of $\eta_{p,r}$ unchanged. Its global depth cap is $V(t)+1$.

\emph{Diagonal protection.} Raw-evaluate all the protected syntax DAGs at $B_n$ along this provisional descent. Record every generated numerical value and every address on each final output orbit. Protect every leaf block intersecting this record. By the uniform event budget fewer than $2^{t-2}$ leaf blocks are protected. Finalize $\eta_{p,r}$ by putting a chain of length $L(t)-1$ on the reserved even-spaced addresses of every unprotected leaf block and setting the parent of its candidate clock $v+1$ to the last reserved chain address. Its depth becomes $L(t)$, while the leaf vertex itself still has parent zero. Protected blocks remain unchanged. No altered address occurs in a recorded raw trace or final output orbit. The layout bound gives $B_n+J<E_n$ since $J\le M<2^{t-2}$. Lemma~\ref{lem:stage-protection}(ii) therefore gives agreement after this finalization and every future-stage change, with output depths preserved. Thus for every legal oracle-free unary source $C$, eventually on all stages,
\[
 D_{\eta_{p,r}}(C(B_n))\le V(t_n)+1.
\]
This is raw trace agreement with the final descent; admissibility under the provisional descent is not used.

Define $\theta_{p,r}$ from the finalized $\eta_{p,r}$ layout by changing every internal vertex's two branch-satellite parents, including both root branch satellites, to the safe vertex $v_*$ of that stage. This is a strict two-step descent since $v_*$ lies below all internal vertices. Both original branch-satellite parents and the safe vertex have depth one; the visible-clock link is unchanged. Hence all depth values, including those of the high clocks and the root chain, remain unchanged, and the entire $B_n$-orbit is unchanged as well.

\emph{Polynomial binary computability.} For input bit length $m>1$, process a stage iff $m_n<m$, equivalently $4t_n\le\lfloor\log_2(m-1)\rfloor$ (handle $m=1$ separately). Test before constructing $m_n,a_n$. Each processed table has length $2^{3t_n}\le m^{3/4}$ and addresses of at most $m$ bits; protected raw evaluation, including output orbit enumeration, costs fewer than $2^{t_n-2}\le m^{1/4}$ events. By the explicit encoding, $n\le t_n$, argument tuples and invocation stacks have size at most $n$ (iterate folds). Every value is at most $B_n+J<E_n<2^m$. Enumerate strings of length at most $n$ and validate syntax; copying tuples, successor operations, table scans, event recording and marking leaf blocks all have polynomial bit cost per event. There are at most $m$ processed stages. The next $t_n$ is computable in binary in polynomial time from the preceding $t=O(\log m)$; use exact integer powering and root search for rational powers. The early test avoids oversized tables. This reconstructs the diagonal choices and both descents in polynomial time, returning zero in gaps and redirecting the indicated satellites for $\theta$. These are external algorithms, not source primitives.

\emph{Active set and deterministic degree.} The single Boolean source
\[
 [D(B)>2]\land[D(S(B))=2]\land[D(S^2(B))=2]
\]
marks exactly the roots in both descents: every other chain address of depth greater than two is followed by an address of depth one, the high clock at a good leaf and $B_n+3$ are followed by gaps, and branch satellites have depth two. Gaps prevent cross-block exceptions. These fixed-depth tests are legal by Lemma~\ref{lem:fixed-depth}. Put $A_{p,r}=\{B_n:n\ge1\}$. Its depths are unbounded. For $\eta_{p,r}$, any unary witness of degree $e<\lceil k/p\rceil$ in Theorem~\ref{thm:unary-clock} would imply $t_n^k\le K(V(t_n)+1)^e=O(t_n^{pe})$ at every sufficiently late stage by diagonal protection, a contradiction. In both descents the fixed-word unary clock $\rho(S^3(B))$ has depth $V(t_n)\ge t_n$ on $A_{p,r}$, giving the upper bound $\lceil k/p\rceil$. Guarded parity gives a nonvacuous example for every $k$; the argument applies to every deterministically definable aggregation with this active set.

\emph{Fresh-coin clock for $\eta_{p,r}$.} Define a branch function with frozen $v$ and a Boolean clock $c$, base $\eta_{p,r}(S(v))$, constant positive step $\eta_{p,r}(S^2(v))$, and earlier majorant $v$. Both branches are globally at most $v$ by the two-step decrease property (also at zero). Let $W(B,y)$ have base $B$, transition applying this branch function to the previous state and a single fresh fair coin, and earlier bound $B$. The bound holds on every input and coin stream. At $y=B_n$ it makes exactly $t_n$ independent branch choices from the root and arrives uniformly at the $2^{t_n}$ leaf vertices. The random clock $S(W(B,B))$ has depth $L(t_n)$ with probability at least $3/4$ at every active budget. Write $R(B)=S(W(B,B))$; it is oracle-free.

For finite $r$, put $e=\lceil k/r\rceil$, so $L(t_n)^e\ge t_n^k$. For $r=\infty$, put $e=1$; the inequality holds at all but finitely many stages for each fixed $k$, and enlarging a fixed multiplicative constant handles those stages. In both cases $L(t_n)\ge t_n$. Thus $R$ witnesses $q_{\rm out}(A_{p,r})\le e$ in Definition~\ref{def:prob-clock}. The returned-clock upper bound in Theorem~\ref{thm:prob-sandwich} below (proved independently of this construction) gives $d_{\rm rand}\le e$, using a single frozen sample per trial. At $B_n$, $H(B_n)=L(t_n)$: a good leaf clock lies below the root, and all previous depths and the visible chain are at most $L(t_n)$. Hence $q(A_{p,r})=e$, and Theorem~\ref{thm:random-growth} gives the matching lower bound.

\emph{No fresh-coin advantage for $\theta_{p,r}$.} Retain the previous prefix and current suffix $[v_*,E_n]$. This descent-closed region has cap $V(t_n)+1$; its polynomial right expansions meet no omitted nonzero parent, by the superpolynomial stage gaps and the placement of hidden leaves below $v_*$. The protected-domain consequence of Lemmas~\ref{lem:raw-cap}--\ref{lem:successor-locality} bounds degree-$d$ queries uniformly in coins by $O(t_n^{pd})$. The adjacent-count coupling lower bound of Theorem~\ref{thm:random-spectrum} requires at least $t_n^k/6$ in expectation on some oracle, so $d\ge\lceil k/p\rceil$. The visible clock attains this bound for both minima.
\end{proof}

\paragraph{Full joint degree spectrum.} For fixed $k$, the complete set of realizable pairs $(d_{\rm det},d_{\rm rand})$ for deterministically definable single-block symmetric Boolean aggregations over polynomial-time strict descents is
\[
 \{(-\infty,-\infty),(0,0)\}\ \cup\ \{(a,b):1\le b\le a\le k\}.
\]
Indeed, for a positive pair choose $p=k/a$, $r=k/b$ in Theorem~\ref{thm:random-gap} and use guarded parity. The zero and absent cases follow from Corollary~\ref{cor:budget-growth} and Theorem~\ref{thm:random-growth}, which also exclude any other pairs.

\subsection{Probabilistic clock capacity and the extraction obstruction}
\begin{definition}[Visited and returned probabilistic clocks]\label{def:prob-clock}
For a nonempty set $A$ of positive budgets and fixed $k\ge1$, let $t=D_\rho(B)$. For $e\in\{0,\ldots,k\}$ and an integer $K\ge1$, call an address $x$ good at $B$ if
\[
 D_\rho(x)\ge t\qquad\text{and}\qquad t^k\le K D_\rho(x)^e.
\]
In the given source basis with fresh independent fair coin leaves, define $q_{\rm hit}(A)$ as the least $e$ such that there are a fixed legal oracle-free unary randomized source $R$, a constant $K$, and a real $\alpha>0$ with the following property: on every $B\in A$, with probability at least $\alpha$, the evaluation of $R(B)$ visits a good address. Here visits include invocation inputs, computed numerical values, fold clocks, orbit addresses and the final output, but not unevaluated majorants. Define $q_{\rm out}(A)$ by the same condition with the final scalar output itself good. Set both ranks to $-\infty$ for empty $A$. The exponent $k$ always suffices for nonempty $A$ by returning $B$. The threshold $\alpha$ is fixed independently of the budget; it need not be $2/3$.
\end{definition}

\begin{lemma}[Pathwise query bound by the largest visited clock]\label{lem:pathwise-cap}
For any fixed source of degree $e\ge0$, along any evaluation at a positive budget $B$, let $L$ be the maximum of $D_\rho(B)$ and the depths of all entered fold clocks in that evaluation. Then the query count is at most $c_F(L+1)^e$ for a source-dependent constant $c_F$. This holds with arbitrary Boolean oracle replies and fresh coins; it uses only the entered clocks, not their hypothetical alternatives.
\end{lemma}
\begin{proof}
Apply the query-count induction of Lemma~\ref{lem:raw-cap} to the actual invocation tree. All evaluated folds have at most $L$ transitions, and for a composition the child query counts add. An oracle leaf contributes one call, and a coin leaf contributes none. The finite dependency order bounds the constants uniformly; no majorant needs evaluation. This gives the claimed exponent on every individual execution.
\end{proof}

\begin{theorem}[Randomized capacity sandwich in the minimal basis]\label{thm:prob-sandwich}
For every strict descent and deterministically definable single-block symmetric Boolean aggregation with nonempty active set $A$, its least fresh-coin bounded-error oracle degree satisfies
\[
 \boxed{q(A)\le q_{\rm hit}(A)\le d_{\rm rand}\le q_{\rm out}(A)\le\lambda_{\rho,k}(A).}
\]
The same inequalities hold with the deterministic binary maximum and total selector $\operatorname{choose}$ of Proposition~\ref{prop:coordinate-anchor} adjoined as oracle-free primitives of degree $-\infty$, with source ranks and degree minima taken in that enlarged basis. At empty $A$ all oracle ranks are $-\infty$; for bounded nonempty active depths they are all zero. In either basis, the upper bound via returned clocks can use query addresses independent of the oracle once the coins are fixed.
\end{theorem}
\begin{proof}
For $q\le q_{\rm hit}$, the additive-maximum argument bounds every visited numerical value of a fixed legal unary source by $B+c$ on all coin streams, for a fixed $c$: induct on dependencies and use each fold's earlier majorant for its prefix states. Since $H(B+c)\le H(B)+c$, a positive probability of visiting a good address implies the numerical growth inequality defining $q(A)$.

For the necessary inequality $q_{\rm hit}\le d_{\rm rand}$, consider a bounded-error source $F$ of degree $e\ge1$. Use the deterministic decoder of Theorem~\ref{thm:block-factorization} and the oracle-free adjacent-count witness construction of Theorem~\ref{thm:budget-exact}. They supply two count-realizing oracle substitutions of adjacent weights $i,i+1$ at every active budget, with different required outputs. Both substitutions are deterministic and globally Boolean. The adjacent-weight coupling in Theorem~\ref{thm:random-spectrum} applies to these witnesses: for $N=t^k$, one has at least $N/2$ eligible coordinates, each queried with probability at least $1/3$. Thus the expected number $X$ of distinct grid queries on that witness is at least $N/6$. Since $0\le X\le N$, $\Pr(X\ge N/12)\ge1/12$. By Lemma~\ref{lem:pathwise-cap}, on this event $N\le12c_F(L+1)^e\le12c_F2^eL^e$; a good address is either $B$ or an entered clock attaining $L$. Substitute the two deterministic witness oracles into two copies of $F$, freezing their parameters and applying the source-order translation of Lemma~\ref{lem:oracle-substitution}. Compose their outputs with a zero function, so both runs are executed under call-by-value. Their combined oracle-free trace visits a good address with probability at least $1/12$ for each active budget, even if the successful witness changes with $B$. The case $e=0$ follows directly from the constant query cap and the same coupling, which force bounded active depths.

For $d_{\rm rand}\le q_{\rm out}$, suppose a returned clock $C=R(B)$ is good with probability at least $\alpha>0$. For positive $e$, first complete a deterministic Boolean trial source $T^P(B,C)$ with $C$ an independent numerical parameter. Given a good $C$, the forest of $K$ independent $e$-clock trees with clock $C$ has at least $t^k$ leaves. For $t>0$, write $W$ for the leaf count, $r$ for its residue modulo $(t+1)^k$ (as a canonical digit word), and $E$ for the overflow bit of Lemma~\ref{lem:clock-overflow} with $h=k$. The oracle-free capacity guard is explicitly
\[
 [t>0]\ \land\ [D_\rho(C)\ge t]\ \land\bigl(E\lor[r\ge t^k]\bigr).
\]
This is the guard of Lemma~\ref{lem:grid-reindex} with the clock frozen as an independent parameter; its overflow test is exact and all word operations are totalized. The parameterized reindexing construction of Theorem~\ref{thm:clock-capacity} and count compiler of Lemma~\ref{lem:cover-count} supply an exact count on the intersection of the good-clock and active-set guards. All these sources are total for independent frozen inputs. The deterministic Boolean trial $T^P(B,C)$ is the readout masked to zero on failed or inactive trials. Complete this whole declaration before forming $T^P(B,R(B))$, so each trial shares one and the same random clock across every residue and count digit. Each trial is correct on its success event and is zero on failure. Take the Boolean OR of a fixed number $m$ of independent such compositions, where $(1-\alpha)^m\le1/3$. On active budgets the error is at most $1/3$ on true outputs and zero on false outputs; on inactive budgets use the deterministic zero-count readout instead. The copies are combined by composition, not by an additional oracle-sensitive fold, so the degree remains at most $e$. Query addresses of each trial are independent of oracle replies. For $e=0$, goodness forces bounded active depths and the finite-depth construction suffices. Finally $q_{\rm out}\le\lambda$ follows from the deterministic unary-clock characterization, which also holds in the enlarged basis by the same argmax construction using maximum and selection directly. In that basis the oracle-substitution lemma uses the additive-maximum majorant normalization proved there, rather than a fixed-coordinate bound. All arguments preceding clock extraction use only bounded Boolean operations, deterministic decoding and the additive-maximum property, hence apply in either stated basis.
\end{proof}

\begin{theorem}[Exact degree-one randomized criterion in the minimal basis]\label{thm:random-degree-one}
For every strict descent and every deterministically definable single-block symmetric Boolean aggregation with nonempty active set $A$,
\[
 \boxed{d_{\rm rand}\le1\quad\Longleftrightarrow\quad q_{\rm out}(A)\le1.}
\]
In particular $q_{\rm out}(A)=d_{\rm rand}$ whenever $d_{\rm rand}=1$, or whenever the deterministic minimum degree is at most two. This assertion requires neither numerical maximum nor unrestricted selection.
\end{theorem}
\begin{proof}
The reverse implication is Theorem~\ref{thm:prob-sandwich}. The bounded-active-depth case has both ranks zero. Suppose therefore that $A$ has unbounded active depths, that $F$ has degree one and bounded error, and first take $k\ge2$ (for $k=1$ the deterministic identity-grid source gives the result).

Call an entered fold query-bearing when its transition has nonnegative oracle degree. In a source of degree at most one, each query-bearing fold has transition degree exactly zero. Moreover, no query-bearing fold occurs within the transition of another evaluated query-bearing fold: otherwise the enclosing transition would have degree at least one, forcing degree at least two at its fold and hence at the root. A transition of degree $-\infty$ contains no oracle-bearing declaration. We may ignore all unevaluated majorant references. Thus every entered query-bearing fold is reached by a path in the unfolded invocation syntax that traverses only composition subcalls and base calls of recursions, never a repeated transition call. There are finitely many such occurrence paths, independently of $B$ and of the oracle and coins, and each occurs once per evaluation. Degree-zero subcomputations make a source-dependent constant number of oracle calls, by the query-count induction with exponent zero. Consequently there are fixed constants $a,b\ge1$ and a finite list of these fold occurrence paths such that, if their entering clocks are $Y_j$ on a run,
\[
 Q\le a+b\sum_j D_\rho(Y_j).
\]
For example this follows by counting the oracle calls outside query-bearing transitions by finite unfolding along composition and base edges, and bounding the calls in each entered transition by its degree-zero constant. Each positive-degree fold lies on one of the listed paths. No hypothesis about the oracle-dependent values of its clock is made.

Use the two deterministic canonical adjacent-count oracle substitutions from the proof of Theorem~\ref{thm:prob-sandwich}. On each of them, after oracle elimination, the distribution of each listed entering clock is the distribution of an oracle-free legal unary randomized source. To construct this source, follow its fixed occurrence path backwards: at the terminal fold return its clock projection; at a composition path into an argument, use that argument's completed extractor on the original input; at a path into the outer function, compose the outer extractor with the original argument sources evaluated once each; at a fold base path use its extractor on the frozen parameters. At the root substitute the earlier deterministic witness parameters. This is a finite composition of legal sources and earlier extractors, with correct arities. Skipped sibling evaluations have no effect on the selected subcall's inputs; deleting their coin consumption does not change its distribution because the coins are independent and fresh. The extractor never follows a repeated transition path. In particular it need not replay a random stream or select between independently varying numerical addresses.

At each active budget, one of the two witness runs has probability at least $1/12$ of making at least $N/12$ distinct grid queries, as in Theorem~\ref{thm:prob-sandwich}. For $N=t^k\ge24a$, the displayed pathwise bound then implies that some listed clock has depth at least $N/(24b m)$, where $m$ is the positive number of paths (the unbounded active depths force $m>0$). Hence, across the two finite lists of clock extractors, at least one has probability at least $1/(24m)$ of producing depth at least $t^k/(24bm)$; this follows from a union bound, even though the successful path can depend on the budget. For all sufficiently large $t$, this depth is at least $t$ since $k\ge2$. The remaining bounded active depths can be covered by the deterministic clock $B$ and a larger fixed multiplicative constant $K$.

Combine the two finite lists and $B$ into one oracle-free unary randomized source by a fixed binary tree of fair choices. At each choice between completed unary sources $f(B),g(B)$, freeze $B$, use base $f(B)$ and constant positive step $g(B)$ on an independent fair Boolean clock, and majorize by $S^c(B)$ for a fixed $c$ dominating both unary additive constants. Both alternatives are selected with probability one half; a discarded base computation does not change the distribution of the independent positive branch. Every extractor thus has a fixed positive selection probability. The resulting returned clock satisfies the goodness condition with exponent one and uniform positive probability at every active budget, proving $q_{\rm out}\le1$. If the deterministic degree is at most two, the only other unbounded-depth possibility is $d_{\rm rand}=2$, when the sandwich forces $q_{\rm out}=2$. This proves the final statement.
\end{proof}

The general minimal-basis equality between visited and returned clock ranks remains open.

\subsection{Complete reach envelopes do not determine degrees}
For $R\ge0$, let $E_R(B)$ be the successor-reach sets of Theorem~\ref{thm:local-envelope}, and write $M_R^\rho(B)=\max_{x\in E_R(B)}D_\rho(x)$. This is equivalently the maximum depth of an endpoint of a path from $B,0$ or $1$ with at most $R$ successor steps and arbitrarily many descent steps. The full sequence $(M_R^\rho(B))_{R\ge0}$ contains more information than the running maximum $H(B)$ or any one local envelope.

\begin{theorem}[Identical full reach envelopes, different deterministic and randomized degrees]\label{thm:reach-profile-gap}
There are three strict descents $\rho_{\rm easy},\rho_{\rm many},\rho_{\rm rare}$, all polynomial-time computable in binary input length and independent of $k$, with a common unbounded depth map $D$ and a common oracle-free definable active set $A=\{B_n:n\ge1\}$ of unbounded depths. Their entire orbits at all $B\in A$ agree. In addition,
\[
 M_R^{\rho_{\rm easy}}(B)=M_R^{\rho_{\rm many}}(B)=M_R^{\rho_{\rm rare}}(B)
 \quad(B\in A,\ R\ge0).
\]
For every $k\ge1$, the deterministic and fresh-coin bounded-error minimum degrees of every respective deterministically definable single-block symmetric Boolean aggregation with active set $A$ are
\[
 \begin{array}{c|cc}
 &d_{\rm det}&d_{\rm rand}\\ \hline
 \rho_{\rm easy}&1&1\\
 \rho_{\rm many}&k&1\\
 \rho_{\rm rare}&k&k.
 \end{array}
\]
Hence even the full depth map, active orbits, and all successor-reach maximum-depth profiles at active budgets do not determine either degree in the minimal basis.
\end{theorem}
\begin{proof}
We refine the padded diagonal construction of Theorem~\ref{thm:random-gap} at $p=1,r=\infty$, using equal-cost branches and, for the rare descent, a second probabilistic diagonalization. We describe all changes and the additional bounds. Use the same increasing target depths $t=t_n$ (increase the initial cutoff to $16$), with $t_n\ge 2^{10(n+4)}$ and $t_n>2^{t_{n-1}}+1$ for $n>1$. Put $L=2^t$, $g=2^t$, and use the larger padding $m_n=2^{2^t}$, $a_n=2^{m_n}$, $E_n=a_n+2^{3t}$. The stages lie in disjoint increasing intervals $[a_n,E_n]$. All unused positive addresses have parent zero. Set $\rho(1)=0$ in all three descents.

\emph{Equal-cost layout.} Use the $2^t$ reserved leaf blocks of Theorem~\ref{thm:random-gap}, each containing $L-1$ reserved even-spaced addresses, a depth-one leaf vertex $v$, and its candidate clock $v+1$. After the leaf region put a safe depth-one vertex $v_*$ (with its following address unassigned). Lay out all internal vertices in bottom-up order. For each internal vertex $v$, use an intermediate depth-one vertex $u$ in its own earlier block, above both child vertices. Set
\[
 \rho(v+1)=u,\qquad \rho(u+1)=v_{\rm left},\qquad
 \rho(v+2)=v_{\rm right}.
\]
All these satellites have depth two. The root is again the top $B_n$ of an even-spaced chain of length $t$, and its intermediate vertex is placed before the visible even-spaced chain of length $t$. If $v_{\rm vis}$ is the top of the visible chain, set $\rho(B_n+3)=v_{\rm vis}$ in every descent. Separate all distinct blocks by exactly $g$ unused positive addresses (including the gap before the safe vertex and the gap after the root block). No parent exceeds its address minus two, except that at $1$ the parent is zero. Both branch paths from an internal vertex to its corresponding child use exactly two successor steps, the left one using two descent applications and the right one using one. There are $2^t$ leaf blocks, at most $2(2^t-1)$ internal and intermediate blocks including the root, and two additional blocks. The total layout length is less than $12\cdot2^{2t}<2^{3t}-2^{t-2}$ for $t\ge16$, leaving room for all recorded values below $E_n$ as in the original construction.

\emph{The many descent.} Provisionally give the current leaf-chain addresses and candidate clocks parent zero, retaining earlier stages. The cap is $t+1$. Lemma~\ref{lem:stage-protection} gives $U_n=4(n+2)(t+2)$, $J_n=U_n^{n+1}$, $M_n=2^{n+2}U_n^{n+2}<2^{t-2}$ by the estimate in Theorem~\ref{thm:random-gap}. As there, protect every leaf block meeting the augmented raw deterministic traces of unary DAGs of length at most $n$, restoring the chains and candidate clocks in all other blocks. At least $3/4$ of the leaf blocks are good (depth $L$ at their clock, one at the vertex). Since $B_n+J_n<E_n$, Lemma~\ref{lem:stage-protection}(ii) protects all recorded traces and output depths through future stages. Every fixed legal deterministic unary $C$ therefore has $D_{\rho_{\rm many}}(C(B_n))\le t_n+1$ eventually.

\emph{The easy descent.} Keep the finalized many depth layout, all chain parents, and the common root orbit. Choose the first good leaf in the fixed leaf ordering. Along its root-to-leaf path, swap the two child targets, when necessary, so the direct branch $\rho(S^2(v))$ follows this path. This exchanges the targets at $u+1$ and $v+2$, not the target $u$ at $v+1$. Both exchanged targets have depth one and lie below both satellites. Thus the entire depth map and all active orbits are unchanged.

\emph{The rare descent.} Provisionally reset current leaf-chain and clock parents to zero and point all $2^t$ bottom child links ($u+1$ or $v+2$ at tree distance $t-1$) to $v_*$, leaving higher links and prior rare stages unchanged. The cap is $t+1$. Apply Lemma~\ref{lem:stage-protection}(i),(iv) to every well-formed unary oracle-free DAG of length at most $n$, now including coins. Choose the bottom link $z_n$ minimizing summed visit probability (numerical order breaks ties), at most $M_n/2^t$, hence also an upper bound for each protected DAG. Exact minimization enumerates their $2^{J_n}$ coin words and counts visits at least once per word, including unused suffixes. The common denominator $2^{J_n}$ allows integer comparison; the provisional table is fixed before restoring any current leaf block.

Finalize the current rare stage by restoring the many leaf chains and candidate clocks, and redirect just the selected bottom link $z_n$ to the first good many leaf vertex. All other bottom links still point to $v_*$. Every redirected link still has depth two. Thus the full depth map, including the high leaf blocks, is identical for all three descents, and the common root orbit is untouched.

For rare-stage protection, the previous prefix and suffix $[v_*,E_n]$ form a descent-closed region under the provisional descent. Its right expansion by $M_n<g$ excludes every current leaf block and future stage. By Lemma~\ref{lem:stage-protection}(iii),(iv), the only possible current trace change is a visit to $z_n$; all depths outside the leaf blocks agree since the changed link still has depth two. Future changes above $B_n+J_n$ affect neither trace nor visited depths. As $\log_2 M_n=O((n+2)\log((n+2)(t+2)))=o(t)$, every fixed legal unary oracle-free randomized source $R$ eventually satisfies
\[
 \Pr(\text{evaluation of }R(B_n)\text{ visits depth }>t_n+1)\le M_n/2^{t_n}\to0.
\]
This includes implicitly enumerated clocks and returned values.

\emph{Binary polynomial time.} With input bit length $m$, reconstruct stages only while $m_n<m$, equivalently $t_n\le\lfloor\log_2\lfloor\log_2(m-1)\rfloor$ for $m>2$. This integer test precedes constructing $2^{2^{t_n}}$ or the stage location. In a processed stage $2^t\le\log_2 m$, layout length is $2^{3t}\le(\log_2 m)^3$, and stored addresses have at most $m$ bits. Besides at most $M_n$ deterministic events, rare protection uses at most $2^{n+1}2^{J_n}J_n$ events with $J_n<2^{t-2}$, so $2^{J_n}\le m^{1/4}$ and other factors are polynomial in $\log m$. Exact counts use $J_n+n+O(1)$ bits. The explicit-encoding simulation and bit-cost argument of Theorem~\ref{thm:random-gap} apply, including polynomial table scans to mark bottom links, at most $m$ processed stages, and binary computation of the next target depth. Easy and rare parent tables are reconstructed alongside many. All three algorithms are polynomial in $m$.

\emph{Identical reach profiles.} The root guard from Theorem~\ref{thm:random-gap} still marks exactly $B_n$: intermediate blocks have depths one and two. For $R\le2t+1<g$, contract movements within each block. No such path crosses an interblock or stage gap by successors alone; descents from gaps go to zero. Cross-block descents use only the assigned satellites. The visible chain is reached via $B+3$ at cost three. A direct child link costs at least two successors (reach $v+2$); the indirect route via $v+1,u,u+1$ also costs at least two. This includes entry from the lower root chain. The visible chain, safe vertex, zero and prior stages cannot return to the current tree without crossing a gap. Thus any actual leaf is reached at its depth-one vertex after $t$ child links, costing at least $2t$ successors. Its high chain lies below that vertex, with sole entrance via $v+1$, at one further successor. Each descent has a path of this cost to a good leaf (in rare, use the selected link). Previous depths are below $t$ and future stages are inaccessible in this range. Therefore
\[
 M_R(B)=\begin{cases}
 t,&0\le R<3,\\
 t+1,&3\le R<2t+1,\\
 L,&R=2t+1.
 \end{cases}
\]
For $R\ge2t+1$, all depths at addresses $\le B$ are at most the already attained $L$; every $B<y\le B+R$ is reachable by successors and no greater address is reachable. Thus $M_R(B)=\max(L,\max_{B<y\le B+R}D(y))$, independent of the descent even at future stages.

\emph{Degrees.} The deterministic unary theorem and protection for the many descent force $d_{\rm det}=k$ on the unbounded root depths. In the easy descent, a legal fold with base $B$, transition $v\mapsto\rho(S^2(v))$ and bound $B$, evaluated at clock $B$, follows the chosen direct branch exactly $t$ times; its successor is a good clock of depth $2^t$ on every root. This is legal on all inputs since $\rho(S^2(v))\le v$. The unary criterion gives degree one for every fixed arity, absorbing finitely many small depths into the constant. In the many descent the two branch maps $v\mapsto\rho(S(\rho(S(v))))$ and $v\mapsto\rho(S^2(v))$ are both globally bounded by $v$. As in Theorem~\ref{thm:random-gap}, select between them by a fresh Boolean coin with frozen $v$, then iterate on clock $B$ and take the final successor. The clock has depth $L$ with probability at least $3/4$. The returned-clock upper bound in Theorem~\ref{thm:prob-sandwich} yields randomized degree one. Neither easy nor many can have degree zero on unbounded active depths. In the rare descent the probability protection implies $q_{\rm hit}(A)=k$: for every $e<k$ and fixed $K$, $t_n^k>K(t_n+1)^e$ eventually, so no fixed source visits a good address with a uniform positive probability. Theorem~\ref{thm:prob-sandwich} gives $d_{\rm rand}\ge k$ and the ordinary identity-grid source gives both upper bounds $k$. Guarded parity is a nonvacuous definable aggregation for every arity on all three descents. The conclusions apply to every respective definable symmetric Boolean aggregation with the common active set.
\end{proof}

\subsection{Turing degrees and algebraic incomparability}
Classical subrecursive degree theory distinguishes restricted recursion from ordinary relative computability (cf.\ \cite{Axt1959}). The following refinement of Theorem~\ref{thm:same-depth-spectrum} separates both notions from symmetric oracle degree. Here $f\le_T g$ means that $f$ is computable with oracle access to $g$, and $\equiv_T$ means mutual Turing reducibility; a set is identified with its characteristic function.

\begin{theorem}[Turing-degree realization with fixed depth and oracle spectra]\label{thm:turing-antichain}
There are a single polynomial-time computable depth map $D$, a polynomial-time decidable active set $A$ of unbounded depths, and strict descents $\rho_{r,X}$ for every $r\in(\mathbb Q\cap[1,\infty))\cup\{\infty\}$ and $X\subseteq\NN$, such that:
\begin{enumerate}[label=(\roman*),nosep,leftmargin=2em]
\item All descents have depth $D$, the same oracle-free definition of $A$ and identical active orbits. Each $\rho_{r,X}\equiv_T X$; its evaluation takes polynomial binary time relative to $X$, using at most one membership query. Every member of $\mathcal A_{\rho_{r,X}}(B_0)$ is Turing reducible to $X$, and the algebra contains a function of degree $\deg_T(X)$ (the Turing equivalence class of $X$).
\item For every $k\ge1$, the deterministic and bounded-error randomized minimum degrees of every respective deterministically definable symmetric Boolean aggregation with active set $A$ coincide and equal $\lceil k/r\rceil$ for finite $r$, and one for $r=\infty$.
\item For any distinct pairs $(r,X)$ and $(s,Y)$, the two algebras are incomparable under inclusion, witnessed in both directions by their respective descent functions. Noninclusion persists after adjoining any common collection of bounded-displacement primitives.
\end{enumerate}
In particular, at each fixed $r$ every Turing degree occurs, each Turing degree supports an infinite antichain of these algebras, and there is a countably infinite antichain generated by polynomial-time descents. For each fixed $r$, if the common $D$ and $A$ are allowed to depend on $r$, the family can additionally have identical full maximum-depth reach profiles at all active budgets.
\end{theorem}
\begin{proof}
In Theorem~\ref{thm:same-depth-spectrum}'s layout duplicate each height interval (including $\infty$), with satellites $s_{n,r,0},s_{n,r,1}$, and enlarge gaps to $g_n=2^{t_n^2}$; the depth recurrence is unchanged. For type $r=r_j$ keep the local parent at $n<j$; otherwise set the parent of $B_n+1$ to $s_{n,r,\one{v_2(n)\in X}}$. Both satellites have depth $t_n-1$, preserving $D$, the active-set guard and root orbits. The same binary layout search (early gap test $t_n^2\ge m$ for input length $m$) has polynomial bit complexity, as otherwise $t_n^2<m$; duplication is constant overhead. Only a redirected parent needs one query to $X$. Conversely, computing any sufficiently late stage $n=2^i(2u+1)$ and inspecting the redirected parent decides $i\in X$. The depth formulas and guard require no membership query. Since legal evaluation terminates relative to the descent and the descent is internal, (i) follows.

At late stages let $I_n$ be the previous prefix, selected interval and local interval. This is descent-closed with maximum depth $L_n=\lceil t_n^r\rceil+1$ or $2^{t_n}+1$. Its right expansion by $R_n=\lfloor g_n/2\rfloor$ meets no omitted interval; added addresses have depth one. The fixed word $S\rho_{r,X}S(B_n)$ attains $L_n$ within two successors, so the local envelope there is exactly $L_n$. Since $R_n/(L_n+1)^a\to\infty$ for each fixed $a$, Theorem~\ref{thm:local-envelope} gives (ii), with $B$ for the finite early exceptions. Guarded parity realizes every dimension.

For distinct indices there are infinitely many stages with different selected intervals (eventually all for different $r$; otherwise $v_2(n)=i$ for any $i\in X\mathbin{\triangle}Y$). On such stages evaluate a fixed unary source of the second algebra at $B_n+1$ using its descent restricted to its own $I_n$, zero elsewhere. Lemmas~\ref{lem:raw-cap} and~\ref{lem:successor-locality} give agreement and output in $I_n^{+R_n}$ eventually, since the auxiliary depth cap is $L_n$. The first descent's parent lies in an omitted interval, hence outside this set. Interchanging roles gives (iii). The bidirectional expansion argument of Theorem~\ref{thm:robust-spectrum} works unchanged for bounded displacement because $g_n$ dominates every fixed polynomial in $L_n$. Finite variants $X\mathbin{\triangle}\{i\}$ are distinct and Turing equivalent; singleton sets give polynomial-time descents.

For the fixed-$r$ full-profile refinement retain only the two copies of that type, with $t_1=3$ and $t_{n+1}=L_n+2$. The same arguments apply with no exceptional stages. Every address at most $B_n$ has depth at most $L_n$. At radii $0,1$ the maximum is $t_n$ (the selected satellite has depth $t_n-1$); at radius $2$ the high clock of depth $L_n$ is reached. For $R\ge2$ the reach maximum is
\[
 M_R(B_n)=\max\bigl(L_n,\max_{B_n<y\le B_n+R}D(y)\bigr),
\]
since all larger addresses up to $B_n+R$ are reachable by successors and no path can exceed that bound. This is independent of $X$.
\end{proof}
Unlike the generalized-inverse results of \cite{Osipov2026c}, these strict descents realize joint degree spectra and mutual noninclusion; algebraic incomparability does not imply Turing incomparability.

\subsection{Arithmetical complexity of degree minimization}
We now fix the ordinary predecessor descent $\rho(y)=\max(y-1,0)$. Use any effective finite encoding of the source grammar with decidable syntactic validation (including oracle leaves of specified arity). Completeness below is under computable many-one reductions. We use $\Pi^0_1$ for sets defined by a universal number quantifier over a computable predicate, and $\Sigma^0_2$ for an existential followed by a universal number quantifier over such a predicate; $\Pi^0_2$ denotes the complementary class.

\begin{theorem}[Arithmetical complexity of oracle-degree minimization]\label{thm:arithmetical-minimization}
For predecessor descent in the original minimal basis:
\begin{enumerate}[label=(\roman*),nosep,leftmargin=2em]
\item Semantic admissibility of a well-formed source is $\Pi^0_1$-complete, even for oracle-free sources. Equality of legal unary oracle-free Boolean sources is $\Pi^0_1$-complete (also as a promise problem on legal Boolean pairs).
\item Fix $k\ge1$ and $0\le d<k$. The set of codes of legal deterministic unary sources defining symmetric Boolean aggregations of a $(k+1)$-ary oracle whose minimum deterministic degree is at most $d$ is $\Sigma^0_2$-complete. The analogous set for minimum bounded-error randomized degree is the very same set. Hardness holds with the promise of legality and symmetry, even for guarded parity with nonempty active set. In particular exact degree zero is $\Sigma^0_2$-complete, exact degree $k$ is $\Pi^0_2$-complete, and oracle independence (degree $-\infty$) is $\Pi^0_1$-complete on these legal symmetric sources, for either minimum.
\end{enumerate}
The upper bounds for admissibility, equivalence and the at-most-$d$ minimization problems (deterministic or randomized) hold for any fixed computable strict descent, with the same input conventions.
\end{theorem}
\begin{proof}
\emph{Upper bounds.} At fixed inputs, raw evaluation trees branching on fresh oracle arguments and coins are finite by DAG induction and strict descent; record replies to repeated arguments. Joint evaluation with consistent replies and independent streams decides bound violations, and equality of outputs, on those inputs. Enumerating inputs and declarations gives $\Pi^0_1$ legality and equivalence tests. At each budget enumerate assignments to the grid and the finite union of additional raw query arguments, comparing equal-count outputs and testing Booleanity. This gives a $\Pi^0_1$ domain condition. Error probabilities are exact dyadic rationals, so existence of a legal candidate of degree at most $d$ correct on all inputs and interpretations is $\Sigma^0_2$, even intersected with this domain. Only computability of the descent is required.

\emph{Event guards.} Make an empty-input deterministic machine $M$ run indefinitely (non-event idle loop after termination), visiting a distinguished control $q_*$ for exactly one step per signal. The compiler of Theorem~\ref{thm:space-budget}, without input or coin leaves, computes its state at step $s$ for $B=C^{s+1}$ with a sufficiently large effectively chosen constant $C\ge2$: tape length is $O(s+1)$, all fields fit radix $\lfloor B^{1/4}\rfloor$, and $s\le B$.

Using its bounded quotient $Q$, let $U(B,a)$ divide by $C$ repeatedly, starting at $B$ with bound $B$. For $B>1$ a Boolean fold on $B$ checks that no lower index $a$ satisfies $U>1$ and $U\ne\mul(B,C,Q(B,U,C))$. This holds exactly at powers $C^j$, $j\ge1$: exact divisions reach one within $B$ steps, while a nonpower has a quotient greater than one not divisible by $C$. A second $B$-bounded fold counts lower indices with $U>1$, returning $J(B)=j$ on powers. Conjoin $B>1$, the power test and the compiled event-state test after $\rho(J(B))$ steps (ignore the scanned symbol). All tests are globally Boolean with earlier projection/constant bounds. This gives an effective guard
\[
 \{B:G_M(B)=1\}=\{C^{s+1}:M\text{ visits }q_*\text{ at step }s\}.
\]
Signals are not repeated by padding.

\emph{Hardness.} For a machine signalling once on halting, $G_M=0$ identically iff it never halts. Equality with zero proves (i); a fold with base $G_M$, constant-zero step and bound zero is legal iff $G_M=0$ identically. For a computably enumerable set $W_e$, $\mathrm{FIN}=\{e:W_e\text{ finite}\}$ is $\Sigma^0_2$-complete: given a computable $R(e,i,j)$, enumerate at stage $s$ the least $i\le s$ satisfying $R(e,i,j)$ for all $j\le s$, or $s+1$ if none. The least true witness eventually stabilizes, or each bounded candidate set is eventually excluded. Finiteness is itself existential-universal (a bound on enumerated elements).

Compile a first-listing enumerator of $W_e$ into a signalling machine. Canonical-grid parity guarded by $[B=1]\lor G_M(B)$ is legal and symmetric with nonempty active set finite iff $e\in\mathrm{FIN}$. Since $D(B)=B$, Corollary~\ref{cor:budget-growth} and Theorem~\ref{thm:random-growth} give both minima zero for finite nonempty activity and $k$ for infinite activity; empty activity gives $-\infty$. This proves all promised at-most-$d$ hardness claims. Exact zero adds existence of an active budget; exact $k$ is unbounded activity ($\forall N\,\exists B>N$ active). Activity at one budget is decidable, so the corresponding $\Sigma^0_2$ and $\Pi^0_2$ upper bounds survive the domain condition; FIN and its complement give hardness. Parity guarded by the halt-event alone gives $\Pi^0_1$-hardness of independence, whose upper bound tests no activity universally. All hardness inputs are legal except for the admissibility problem itself.
\end{proof}
Consequently on legal symmetric predecessor sources, exact deterministic or randomized minimum degree is computable in $0''$ (the second Turing jump), and is $0''$-hard under Turing reductions by FIN; the first jump alone does not suffice.

\subsection{Space--budget correspondence and query depth}
\label{sec:space-budget}
Fix predecessor descent. For a binary word $x$ of length $n$, let the binary oracle $P_x(j,i)$ be its $i$th bit for $1\le i\le n$, and zero otherwise, independently of $j$. A source receives $(B,n)$, with $B$ a numerical budget. For integer-valued $s(n)\ge\lceil\log_2(n+2)\rceil$ computable in $O(s(n))$ space (including its binary representation), use budgets $B=2^{c s(n)}$ with fixed positive integer $c$. The budget depends only on length and is constructible in $O(s(n))$ space. Take the union over fixed globally Boolean sources $F$ and constants $c$, recognizing a language by the value of $F^{P_x}(B,n)$ (or its bounded-error or existential acceptance semantics). Randomized machines use fresh bits and worst-case time $2^{O(s(n))}$; existential acceptance interprets bits as nondeterministic choices.

\begin{theorem}[Space--budget correspondence in the predecessor basis]\label{thm:space-budget}
For every such $s$:
\begin{enumerate}[label=(\roman*),nosep,leftmargin=2em]
\item A fixed legal source on inputs at most $B$ is evaluable in $O_F(\log(B+2))$ work space and $(B+2)^{O_F(1)}$ time with unit-cost input-oracle access (or polynomial overhead to scan an ordinary input tape). The evaluation preserves the input-oracle transcript and fresh-coin distribution. A deterministic Boolean source of oracle degree $d\ge0$, at fixed $B,n\le B$, induces a binary branching program of width $(B+2)^{O_F(1)}$ and at most $O_F((B+1)^d)$ query layers; degree $-\infty$ requires no query.
\item Every fixed deterministic, binary-choice nondeterministic or fresh-coin one-work-tape machine has an effective single-state predecessor compiler for its bounded computation, with frozen inputs $(B,n)$ and step clock $T$. It uses oracle degree at most one, and has an all-input numerical bound $B$ on the encoded configuration. It is exact when $T\le B$, the radix is at least two, the endmarkers fit it, and all configuration fields through step $T$ fit it (on all relevant paths). In the randomized case the acceptance distribution is preserved; halting states stutter.
\item Under the above budget convention, Boolean sources characterize $\mathbf{DSPACE}(O(s(n)))$ and, with existential acceptance, $\mathbf{NSPACE}(O(s(n)))$. With one-sided or two-sided bounded error they characterize the corresponding $O(s(n))$-space, $2^{O(s(n))}$-worst-case-time machine classes. In all four cases degree at most one already suffices. Polynomial numerical budgets give exactly $\mathbf L,\mathbf{NL},\mathbf{RL},\mathbf{BPL}$ respectively. Deterministic budgets $2^{O(n)}$ give linear space; the union of budgets $2^{n^{O(1)}}$ gives $\mathbf{PSPACE}$.
\end{enumerate}
\end{theorem}
\begin{proof}
For (i), Lemma~\ref{lem:oracle-query}'s additive-maximum induction bounds every invocation value by $B+c_F$ for a fixed constant. Evaluate each predecessor fold iteratively with one state and an increasing lower index; the finite DAG bounds the number of active frames and registers. This gives logarithmic space, polynomial time by the event-count induction of Lemma~\ref{lem:raw-cap}, and the stipulated query and coin transcript. For fixed $B,n$, compress deterministic intervals between successive queries to transitions on complete retained configurations (including absorbing terminal answers). Their number is polynomial in $B+2$; a query vertex has its address as label and a successor for each answer bit. On any fixed input no retained configuration can recur at a query boundary, by determinism and termination. Lemma~\ref{lem:oracle-query} with $H(y)=y$ bounds the number of layers; out-of-range queries have fixed answers.

For (ii), declare $Q(B,x,d')=0$ at $d'=0$ or $d'>B$. Otherwise a $B$-bounded counting fold on $\can(B,x)$ counts lower addresses $a$ satisfying $\operatorname{Rem}(B,d',a)=d'-1$. Its value is $\lfloor\min(B,x)/d'\rfloor$ for $d'>0$. For $d'>0$, the corresponding remainder is $\rd(\can(B,x),\mul(B,d',Q(B,x,d')))$. For $B\ge2$, a $B$-bounded fold on $B$ retains the largest positive index $r$ with $Q(B,Q(B,Q(B,B,r),r),r)\ge r$. This is precisely $r^4\le B$, so it computes $R=\lfloor B^{1/4}\rfloor$; use $R=0$ when $B\le1$.

Use a two-way work tape and a separate read-only input head; standard multiple-tape normalization has constant-factor space and polynomial time overhead. Pack four fields $(q,i,u,v)$ in radix $R$: finite control with scanned symbol, input head position ($0,n+1$ are endmarkers), and two stacks of visited work symbols, nearest symbol in the least significant digit. Each stack uses fixed base $a$ larger than the alphabet, with nonzero digits including blank and zero for the empty stack. At $R\ge2$, $n+1<R$ and fields $<R$, the packed word is less than $R^4\le B$. Decode by successive quotients and the above remainders, pack by capped Horner multiplication. Canonicalization and zero-modulus defaults totalize these functions.

The earlier transition decodes the fields and selects a finite instruction using $q$, an input bit (overridden at endmarkers) and an optional choice bit. A move pushes the written symbol on one stack by $w\mapsto aw+\text{digit}$ and pops the other using $Q(B,w,a)$ and the above remainder modulo $a$, supplying blank from an empty stack; a stationary step changes only control and scanned symbol. Update the input head by capped successor or predecessor within the endmarkers. Use $\can(B,n)$, a capped endpoint, capped arithmetic and the $B$-bounded selector on all inputs, with a default for unsupported states or $R<2$. The initial code and every transition are bounded by $B$, including malformed inputs. On valid trajectories all fields and $n+1$ fit the radix, so no correct stack push, head update or packing operation saturates; empty stacks account for newly visited blanks. Declare the transition by composition with one input query $P_x(n,i)$ and, if needed, one fresh bit. Iterate it in a single fold on $\can(B,T)$ with frozen $(B,n)$ and earlier bound $B$. The transition has degree zero, the fold at most one, with all bounds oracle-free. The control test is oracle-free and globally Boolean. Halting states stutter; surplus queries and bits are ignored. Sampling one independent bit each step preserves the law even when a bit is unused. Replacing the input leaf by zero and omitting coins gives the empty-input deterministic compiler used in Theorem~\ref{thm:arithmetical-minimization}.

For (iii), $O(s)$ work space gives $O(s)$-bit configurations (the input head costs $O(\log(n+2))$); deterministic halting runs and shortest accepting nondeterministic paths have length at most their number, $2^{O(s)}$. Randomized time is bounded by hypothesis. Choose $c$ so $B=2^{cs}$ covers the step bound, all fields (stack lengths $O(s)$) and $n+1$ fit $R$, uniformly over permitted paths. Run the compiler at $T=B$; unfinished paths reject and halting states stutter. Conversely (i) evaluates each source in $O(s)$ space and $2^{O(s)}$ time; computing $n$, constructing the budget and implementing logical input queries on the read-only tape preserve these bounds. Substituting logarithmic, linear or polynomial $s$ gives the asserted classes.
\end{proof}

Degree zero cannot decide unbounded parity even at bounded error. Degree one suffices for equality, but one left-to-right pass on two $m$-bit words requires $2^m$ midpoint states (distinct first words must be distinguished), beyond polynomial-budget workspace.

\paragraph{Query-sensitive normal forms.} A query machine accesses the word only by explicit requests at a virtual nonnegative input-head index $i$ (unit moves suffice, with length-marker tests free of input queries). Indices outside $[1,n]$ return zero. The head field in the packed compiler now need only fit its radix, rather than be confined to the endmarkers. A transcript records ordered indices and replies, including repeats, and the final Boolean answer; for $P_x(j,i)$ ignore $j$. Padding appends index-zero queries. A length-only query cap $Q(n)$ constructible in $O(s(n))$ space is supplied as a frozen input $Q\le B$, never as input-word-dependent advice.

\begin{theorem}[Query-budget simulation and sharp transcript degree]\label{thm:query-normal-form}
For predecessor descent in the original basis (the block-count obstruction holds for any strict descent):
\begin{enumerate}[label=(\roman*),nosep,leftmargin=2em]
\item Any fixed query machine with worst-case time $T\le B$, at most $Q\le B$ requests and configurations fitting the packed compiler admits a uniformly legal simulation of degree at most one with exactly $Q$ queries: its transcript is the machine transcript padded to $Q$. Degree at most two suffices without padding. Both hold with fresh coins, in distribution. Fixed constant $Q$ permits degree zero with padding and degree one without; $Q=0$ needs no oracle.
\item Every fixed source of degree at most zero executes a fixed number of queries, independent of inputs, oracle and coins. At degree at most one its query sequence partitions into at most a source-dependent constant number of consecutive blocks, each length determined by the history before its first query; addresses within a block can depend on previous replies. Conversely, at the same space scale $s$ (allowing length-only rebudgeting), degree at most one realizes exactly the transcript laws of $O(s)$-space, $2^{O(s)}$-time query machines announcing at most a fixed number of blocks, each with its exact query count before the block begins.
\item Left-to-right search stopping at the first one or the end has exact transcript degree two at unbounded lengths. The lower bound holds for every strict descent, arbitrary length-only budgets and fresh coins with exact transcript law. Padded to $n$ queries its minimum degree is one.
\end{enumerate}
\end{theorem}
\begin{proof}
For (i), modify the packed transition to have an explicit request state and a reply step taking a supplied bit; internal steps need no input oracle. The virtual index uses the same radix field, capped arithmetic and bound $B$ on all inputs. A $B$-step internal-phase fold, with bound $B$, runs until request or halt and then stutters, of degree $-\infty$ even with coins. Start by applying it to the initial configuration. A request step reads the pending index, consumes one reply and completes another internal phase; at halt it instead reads index zero and retains the state. Use this as transition of a fold on $\can(B,Q)$: exactly one input leaf per step, bound $B$, degree at most one. For the unpadded version, execute the request step only in an inner fold on the Boolean request flag, with base the current capped state and bound $B$. The flag is computed before that fold, so no query occurs at flag zero. Its degree is one; the outer fold has degree at most two. Induction at request boundaries proves exact simulation since each internal phase has enough steps and stutters after stopping. Random draws discarded during stuttering are independent; conditional on the past, subsequent used bits remain fresh. Thus the joint transcript law is preserved up to the stated padding. For fixed $Q$ unroll either outer fold into $Q$ compositions. Capping and totalization as in Theorem~\ref{thm:space-budget} ensure all-input bounds.

For (ii), induct on the finite DAG. Degree $-\infty$ executes no query. At degree zero a composition adds fixed counts, and a fold contributes only its base's count since its transition has degree $-\infty$. At degree one compositions concatenate bounded block lists; a fold evaluates its base then runs a predetermined number of degree-zero transitions, each with fixed query count. Their concatenation is one block of known length. An oracle leaf is a singleton. Certificates are not executed. This bounds the number of nonempty blocks independently of inputs and coins. For predecessor, announcing lengths uses existing logarithmic space (clock depth times fixed transition count). Conversely have the machine announce each nonzero block length in its virtual head field at a special control state, using unit moves before the first request. Enlarge $B=2^{cs}$ for fields, time and counts. An oracle-free phase stops at announcement or halt. A block compiler extracts length $l$ (zero at halt), advances beyond the announcement by an oracle-free phase and folds on $l$ using the degree-zero request step of (i), now stopping internal phases also at announcements. Bounds are $B$; the exact last request reaches the next announcement or halt. Compose the fixed number of block compilers, with zero-length blocks after halt. Degree is at most one and transcript law is preserved.

For (iii), run an exact simulator on $0^n$, fixing its coin stream. If a block has at least two queries, change the bit at its first queried index to one. The earlier transcript uses strictly smaller indices, so the entry history with the same coins is unchanged. The block must still have its predetermined length, contradicting immediate termination. Thus $n$ singleton blocks are needed on $0^n$, impossible for a fixed degree-one source. Exact randomized transcript law entails correctness on every stream, since a violating finite run has positive cylinder probability. The search machine uses logarithmic space, polynomial time and at most $n$ requests, so (i) supplies upper bounds. Unbounded padded query count excludes degree zero by (ii).
\end{proof}

\paragraph{Uniform branching programs.} At polynomial budgets Theorem~\ref{thm:space-budget}(i) gives logspace-uniform branching programs: initial state, labels, successors and readout are logspace-computable from length, layer and state (use a polynomial cutoff on malformed configurations). For $d\ge0$ pad to $O_F((B+1)^d)$ layers with terminal dummy queries. Conversely a polynomial-width layered family with logspace-constructible polynomial length $Q(n)$ and these uniform transitions is a logspace query machine (unit head moves cost polynomial time). With a larger polynomial budget, Theorem~\ref{thm:query-normal-form} simulates it at degree one without increasing query count. Standard width/length lower bounds transfer in the forward direction (fixed-answer queries can be replaced by a bit test with identical successors). For example, the explicit Boolean family in \cite{BeameJayramSaks2001} forces more than $(1+\epsilon)n$ worst-case queries for some $\epsilon>0$ and all sufficiently large family lengths in every fixed polynomial-budget deterministic source computing it, by their subexponential-size branching-program lower bound. This transfer is not a new lower bound. Applying Theorem~\ref{thm:query-normal-form}(i) to a source's evaluator after length-only rebudgeting at the same space scale gives degree-one padded and degree-two exact transcript simulations, using a constructible upper bound on the old query count. Fixed-budget degree is not ordinary space.

\section{Adaptive threshold query lower bounds}\label{sec:threshold-overhead}
Write $[N]=\{1,\ldots,N\}$ and fix the exact threshold $[|x|\ge\tau]$ on $x\in\{0,1\}^N$, with integers $N\ge1$, $1\le\tau\le N$, where $|x|$ counts ones. Put $M=\min(\tau-1,N-\tau)$. Queries include repetitions; $Q_{\max}$ denotes the worst-case number. The elementary $N$-query adversary answers the first $\tau-1$ distinct queries with one and subsequent fresh queries with zero: until full coverage, a completion with an unread zero exists at weight $\tau-1$, and flipping that zero changes the output. Repeated queries must receive their earlier answers.

An actual-query-layered binary branching program has a coordinate label at every nonterminal node and a successor for each reply in the next layer. Width is the number of nodes at a layer. We allow arbitrary adaptive labels, repetitions, early termination and nonuniformity. No early halt is possible through any layer $H<\min(\tau,N-\tau+1)$, by the minimum certificate sizes. We will also use deterministic source evaluators with variable-length fragments.

A \emph{switch} is a pair of consistent fragments with common entry and complete exit configurations. Its footprint is their support union. Independent switches have mutually disjoint footprints avoiding all fixed assignments; every orientation choice is feasible through a common continuation. A configuration includes every datum determining that continuation, including any observable time or query count. Marked fixed repeats must be actual repeats on every orientation. The fixed dictionary records coordinates actually read by the fixed fragments, not merely prescribed unread bits. Every coordinate in a free footprint is read by at least one of its two orientations.

\emph{Common freezing rule.} Explore a path from the common endpoint, stopping just before the first query to a fixed assignment, a reserved footprint or an earlier coordinate on that path. If it hits a free footprint, freeze its unique switch to a branch actually reading that coordinate; release the unused reservation. All later fixed fragments avoided the footprint and every switch has a common exit, so earlier marks and fragment entries persist. Append the fresh portion and answer the conflicting query consistently. It is an actual repeat on all remaining choices: a fixed coordinate was previously read, a frozen footprint coordinate was read in the chosen branch, and a coordinate repeated within the new path was read in its fresh portion. The fresh portion avoided every previously reserved coordinate, so freezing cannot change it; only the conflicting reply may differ from exploration. A conflict deletes at most one switch and pays one repeat; otherwise disjoint equal-exit fragments may be added as a new independent switch. After $J$ such iterations with $r$ conflicts and $f\le r$ freezes, $a=J-r-f$, hence $a+2r\ge J$.

\begin{lemma}[Switch freezing]\label{lem:switch-freeze}
Suppose an exact threshold branching program has width at most an integer $W\ge1$ through integer layer $H<\min(\tau,N-\tau+1)$. Put $J=\lfloor H/W\rfloor$. There is an independent-switch prefix of length $t\le JW$, with $a$ free switches, each consisting of two repeat-free $W$-query fragments of different counts, and $r$ marked fixed repeats, such that
\[
 a+2r\ge J,\qquad |G|\le 2H,
\]
where $G$ is the union of the fixed dictionary and all free footprints.
\end{lemma}
\begin{proof}
Starting with the empty prefix, apply the common freezing rule for $J$ iterations, exploring all paths of length at most $W$ from the current node. If no path conflicts, all binary $W$-reply words are feasible and fresh; the $W+1$ counts and at most $W$ endpoint states yield a different-count pair at a common endpoint. Reserve it. The explored lengths never exceed $H$, so no premature halt occurs. Each iteration advances at most $W$ layers; the common rule gives $a+2r\ge J$. Each remaining switch reserves at most $W$ extra coordinates above its actual length, giving $|G|\le t+aW\le2H$.
\end{proof}

\begin{lemma}[One-defect completion]\label{lem:one-defect}
Consider an independent-switch prefix of a total deterministic exact threshold computation, with $a$ switches, $r$ marked fixed repeats and reserved union $G$. Choose a baseline and an alternative for each switch, with read supports $A_i,A'_i$. Assume that whenever the actual bits on $D_i=A'_i\setminus A_i$ match the alternative replies, changing only baseline-read bits in $A_i$ can realize the alternative, preserve every other fragment and strictly increase the total weight. Unequal fragment lengths and support cardinalities are allowed if complete exit configurations agree.

After fixing baseline replies and prescribing the alternative replies on all $D_i$, let $c$ be the resulting weight on $G$, and let $d=1$ if some prescribed bit on a $D_i$ is one, and $d=0$ otherwise. If
\[
 0\le c-d\le\tau-1,\qquad 0\le\tau-1-(c-d)<N-|G|,
\]
then some input of weight $\tau-1$ reads every coordinate and incurs at least $r+a-d$ repeats. Thus $Q_{\max}\ge N+r+a-d$.
\end{lemma}
\begin{proof}
Execute the baseline prefix and fix its actual replies. Partition the unread coordinates of $G$ into $O$ and $Z$, according as their prescribed alternative replies are one or zero. Fix $Z$ to zero and require exactly one zero in $O$ if $O\ne\varnothing$. On $C=[N]\setminus G$ require $u=\tau-1-(c-d)$ ones. These constraints are feasible and give total weight $\tau-1$. Answer fresh queries in $O$ with ones until its last coordinate, then zero; in $C$ answer ones until $u$ have been assigned, then zeros. Repeated queries keep their values. If coverage is incomplete, a completion has some unread zero: in $Z$ all bits are zero, in $O$ the defect is still unassigned whenever it has unread positions, and in $C$ the ones-first order leaves a required zero whenever it has unread positions. Halting then contradicts exactness by flipping that zero. Totality on finitely many inputs ensures termination, so the resulting input $x$ has full coverage.

At most one switch has an incompatible alternative-only reply, because there is at most one defect and footprints are disjoint. For each compatible switch the stipulated modification produces $y$ with $|y|\ge\tau$ and the same final prefix configuration. If the suffix on $x$ did not reread a modified coordinate, the two suffixes would coincide, contradicting their different correct answers. Each such repeat is in its own disjoint baseline support, later than the marked prefix repeats. This gives the bound. The decreasing-weight version follows by complementing the grid bits and reversing the threshold output, with threshold $N-\tau+1$ on the complemented bits.
\end{proof}

\begin{theorem}[Unrestricted adaptive branching-program query bound]\label{thm:threshold-bp}
For exact majority ($\tau=\lceil N/2\rceil$, $N\ge4$), width at most $W$ through layer $\lfloor N/4\rfloor$ implies
\[
 \boxed{Q_{\max}\ge N+\lfloor N/(8W)\rfloor.}
\]
For an arbitrary threshold, width at most $W$ through layer $\lfloor M/2\rfloor$ implies $Q_{\max}\ge N+\lfloor M/(4W)\rfloor$. In both cases the later width is unrestricted.
\end{theorem}
\begin{proof}
Use Lemma~\ref{lem:switch-freeze} with $H=\lfloor N/4\rfloor$ for majority and $H=\lfloor M/2\rfloor$ otherwise. Choose the lower-count orientation of each switch. Its alternative is realized, when $D_i$ is compatible, by using alternative replies on $A_i\cap A'_i$ and setting $A_i\setminus A'_i$ to ones. Since both supports have size $W$, the resulting weight on $A_i$ is at least the higher count. Other fragments are unchanged.

For arbitrary thresholds $|G|\le M$ implies the two completion inequalities. For majority $|G|\le 2\lfloor N/4\rfloor\le\lfloor N/2\rfloor$. If $N$ is odd, $c-d\le\tau-1$ directly. If $N$ is even, either $d=1$, or a surviving lower-count switch contains a zero, or there is no switch and $|G|\le\lfloor N/4\rfloor$; again $c-d\le\tau-1$. Always $c\ge d$ and $N-|G|>\tau-1$ in the majority case. Lemma~\ref{lem:one-defect} applies. If $a=0$, $d=0$ and $r\ge\lceil J/2\rceil$. If $a=1$, $r+a-d\ge r\ge\lfloor J/2\rfloor$. For $a\ge2$, $r+a-d\ge J/2+a/2-1\ge J/2$. Thus the additive term is at least $\lfloor J/2\rfloor$; the two floor formulas give the claims.
\end{proof}

Complementing input bits and reversing the output transfers the majority bound to strict majority ($\tau=\lfloor N/2\rfloor+1$), the convention in Definition~\ref{def:oracle-degree}. Thus $Q_{\max}\le N+s$ forces early width $W>N/[8(s+1)]$ for either convention. For $W=o(N)$ the additive term is $\Omega(N/W)$ with an absolute constant.

\paragraph{Comparison with classical lower bounds.} Alon--Maass \cite{AlonMaass1988} and Babai--Pudl\'ak--R\"odl--Szemer\'edi \cite{BabaiEtAl1990} establish superlinear bounds in classical branching-program models for symmetric functions. Lecomte--Ramakrishnan--Tan \cite{LecomteRamakrishnanTan2022} prove a local-function composition lower bound for majority and recover the $\Omega(N\log N)$ length bound for globally constant-width branching programs. That bound is stronger asymptotically under the global width hypothesis; the hypothesis need not hold here. The composition reduction partitions the entire computation into blocks with small interfaces, whereas the present argument constrains only an initial segment. The near-linear-length tradeoff of Beame--Jayram--Saks \cite{BeameJayramSaks2001} gives exponential size for a different explicit Boolean function; a total-size bound does not itself constrain the width of an initial segment when later width is unrestricted. Our conclusion is about actual worst-case queries for majority, not total size or a separation of standard complexity classes. In particular it quantifies the early-state cost of an $N+o(N)$ query algorithm without assuming a small final state space. No optimality or bounded-error randomized extension is asserted.

\subsection{Scalar interfaces in step recursion}
Fix a legal deterministic unary source $F$ at budget $B>0$, with $N=D_\rho(B)^k>0$ grid entries and exact threshold $[N_k^P(B)\ge\tau]$ for every grid assignment (fix off-grid replies to zero). The additive-maximum induction in Lemma~\ref{lem:oracle-query}, applied also to intermediate arguments and fold states, gives a bound $B+c_F$ on all scalar values. Let the integer $s\ge1$ bound their alphabet size, e.g. $s=B+c_F+1$. Use a depth-first, call-by-value evaluator of the finite declaration DAG, with composition arguments evaluated in a fixed order and each fold evaluated bottom-up along its fixed descent orbit. A frame stores its declaration, arguments, control position, and (where applicable) already returned argument values or its current orbit position and scalar state. Oracle-free clock operations and certificate data do not inspect grid bits. There is no observable elapsed time, query counter, cache, or transcript. We may suspend immediately before a query or immediately after its reply, and at subcall and fold-step boundaries; administrative operations are deterministic.

A \emph{scalar window} is either a whole invocation from its entry to its return, or a consecutive segment of complete base/transition calls of a fold, starting and ending at specified orbit positions (including the boundary before the base call). Its entry fixes the stack below the invocation or fold frame, all relevant arguments, and the initial state if present. At the end, temporary subcall frames have been popped; the remaining frame data are determined by the entry and the specified endpoint, except for the returned value or new fold state. Consequently two executions of the same window with equal returned scalars have identical complete continuation configurations. This remains true for different query counts. An orbit may be recomputed instead of stored; its positions are determined by the fixed clock argument and descent, not by oracle replies.

\begin{lemma}[Fresh-query windows]\label{lem:fresh-window-main}
There are positive integers $A_F,b_F$ such that at any fixed continuation with a consistent partial grid assignment fixing its entering history (and possibly unread bits), if some completion makes at least $T\ge A_F$ distinct unassigned queries in the remainder, one can commit an entering history using at most $b_F T$ further distinct coordinates and choose a scalar window making at most $2T$ distinct fresh queries on every completion of its entering assignment and at least $T/A_F$ on some completion.
\end{lemma}
\begin{proof}
Choose $h\ge2$ bounding both the live declaration-stack depth and the length of any strict dependency chain in the fixed source DAG; let $p\ge2$ bound composition arity. Put $L=h(p+3)$. Fix a witness completion and decompose its remaining execution at the current continuation into whole invocations and residual fold segments. A pending atomic oracle leaf, if any, is the first piece. At a live composition frame, after the pending child returns, the remaining argument invocations and the outer invocation are at most $p+1$ pieces; at a live fold frame the remaining complete transitions are one segment. Process the frames from the innermost outward, excluding already accounted work. Finished frames and administrative steps add no queries. This gives at most $L$ pieces along the witness, each with a legal scalar-window entry; later entries need not be fixed before earlier pieces are executed. Stop at the first piece whose inclusion reaches $T$ distinct queries outside the initial assignment. One of these pieces contributes at least $T/L$ new coordinates relative to all earlier replies. Commit the actual preceding history for that piece, costing fewer than $T$ new coordinates. We now have a window of target $v=T/L$, with a witness making at least $v$ fresh queries.

For a partial assignment $U$ at a window entry, let its maximum be the maximum number of distinct queried grid coordinates outside $\operatorname{dom}U$, over all total completions of $U$. These maxima exist since the grid is finite and evaluation is total. Preserve the invariant that the chosen window has maximum at least its current target $v$. If its maximum is at most $2v$, finish. Otherwise use the following rank-decreasing refinement.
\begin{itemize}[leftmargin=* ,nosep]
\item For a composition, take a witness reaching $v$, and the first subcall whose inclusion reaches $v$. Among the at most $p+1$ calls through this crossing, one contributes at least $v/(p+1)$ first occurrences. Commit its preceding history (fewer than $v$ fresh coordinates), descend to that whole subcall and replace $v$ by $v/(p+1)$.
\item For a fold or residual fold segment, order the complete base/transition calls by orbit position. Take the shortest prefix of these calls whose maximum over completions reaches $v$. The prefix is itself a scalar window: its terminal orbit position is fixed independently of replies. If its maximum is at most $2v$, finish with this prefix. Otherwise choose a witness for its maximum. The preceding prefix contributes fewer than $v$ fresh coordinates by minimality, so the last call contributes more than $v$ distinct coordinates not assigned at its entry. Commit that preceding prefix and descend to the last call, retaining target $v$.
\end{itemize}
In either descent the declaration rank strictly decreases, because every composition child and every base or transition is earlier in the DAG. A primitive leaf has maximum at most one, so it cannot require refinement when $v\ge1$. All commitments use actual replies of one witness at that stage and retain the new witness, even if a different completion was used at an earlier stage. The updated assignment includes all preceding replies; hence first occurrences are counted relative to exactly the new assigned domain, not to an assumed disjointness of different calls. Repeated and off-grid queries contribute no new coordinates. There are at most $h$ refinements. Choose $A_F>L(p+1)^h$ and $b_F=h+2$. Then for $T\ge A_F$ every target is at least $T/A_F>1$ and at most $T$; the total number of newly assigned coordinates is at most $b_F T$. The selected window has maximum in $[v,2v]$, proving both bounds. The stack decomposition applies also to a continuation inside an invocation; no restart of the already executed portion is used.
\end{proof}

\begin{theorem}[Full adaptive scalar-source threshold overhead]\label{thm:scalar-threshold-overhead}
At each budget as above, the worst-case number of grid queries alone satisfies
\[
 \boxed{Q_{\max}(B)\ge N+\frac{M}{16A_F(b_F+4)s}-2.}
\]
In particular for predecessor descent and central majority on a $k$-dimensional grid, $k\ge2$, every fixed legal exact source has worst-case total query count at least $B^k+\Omega_F(B^{k-1})$. No coverage, fixed-support or query-order assumption is needed.
\end{theorem}
\begin{proof}
We adapt Lemma~\ref{lem:switch-freeze} to variable-length scalar windows. Put $T=4A_F(s+1)$ and $J=\lfloor M/[(b_F+4)T]\rfloor$. Maintain independent switches, fixed fragments and marked actual grid repeats through a common evaluator configuration, with reserved union $G$ increasing by at most $(b_F+4)T$ per iteration. At each of $J$ iterations fix any orientation of all current switches and fill the remaining reserved bits arbitrarily, solely for exploration. All completions of this assignment reach the common continuation. Since $|G|\le M$ and, for $J\ge1$, at least $T$ bits are free, the residual threshold is nonconstant and the elementary adversary gives a completion reading every free bit. Lemma~\ref{lem:fresh-window-main} supplies an entering history costing at most $b_F T$ fresh bits and a scalar window with the indicated bounds.

Apply the common freezing rule to that history, counting only grid queries. A conflict ends the iteration with a paid repeat; otherwise append the entering history as fixed. In the latter case the explored entry is identical for every surviving orientation. The window bounds were proved under an auxiliary total prescription on $G$; they are used only for candidate completions extending that prescription. Until a candidate hits $G$ or repeats a fresh coordinate, its execution is independent of the other orientations. Thus no uniform window bound over the other orientations is needed. In the long window completion choose more than $s$ fresh coordinates of the same bit (there are at least $4(s+1)$ fresh queries). Starting from that oracle, flip the chosen bits in reverse order of their first queries. Examine the window on every resulting oracle, including the original. If any path has a conflict with the enlarged reservation or repeats a grid coordinate in the window, use its first conflict exactly as for the entering history. This adds at most $2T$ fresh coordinates beyond the entering history: the executed fresh portion is a prefix of one candidate completion covered by the window maximum, and the conflict itself introduces no new coordinate. Fixed off-grid replies require no reservation or charge.

If no conflict occurs, every candidate window uses at most $2T$ distinct grid coordinates outside the reservation. Two indices $i<j$ in the flip chain return the same scalar, since there are more candidates than $s$ values. Use the earlier-index path as baseline, the later as alternative. Their difference set $\Delta$ is nonempty and monotone in sign. Every coordinate of $\Delta$ is read by the baseline: until the first previously flipped coordinate is encountered, its execution agrees with the original long path, and the newly flipped coordinates occur earlier in that path's first-query order. The two complete oracles agree on all alternative-only coordinates since $\Delta$ lies in the baseline support. Thus prescribing the alternative-only replies and flipping just $\Delta$ reproduces the alternative on any compatible completion, with the same exit configuration. Reserve both supports as a free switch, costing at most $4T$ beyond the entering history. This is the modification property of Lemma~\ref{lem:one-defect}, up to its sign.

By the common freezing rule, after $J$ iterations $a+2r\ge J$; the reservation cost gives $|G|\le M$. Keep at least $a'=\lceil a/2\rceil$ same-sign switches, fixing the others at baseline; if necessary complement the grid bits for the decreasing case. The completion inequalities are automatic from $|G|\le M$ for either threshold orientation. Lemma~\ref{lem:one-defect} forces full grid coverage and at least $r+a'-1\ge\lceil J/2\rceil-1$ repeats (if $a=0$ it forces at least $r$). Equality of continuation configurations, not equality of elapsed query counts, justifies every splice. Totality follows from legality and the finite grid domain. Since $T\le8A_F s$, the claimed bound follows; for $J=0$ use the elementary $N$-query adversary. The predecessor consequence uses $N=B^k$, $M=\Theta(B^k)$ and $s\le B+c_F+1$.
\end{proof}

\Needspace{4\baselineskip}
\section{Conclusion}
Accessible unary-clock capacity determines deterministic oracle degree; numerical depth and reach alone do not. The unrestricted randomized capacity characterization remains open. The Turing-degree and minimization theorems connect to classical computability; the space--budget and query normal forms connect to uniform branching programs and isolate adaptive stopping. Switch freezing and one-defect completion force additive threshold-query overhead even with adaptive supports and early termination, both for prefix-width branching programs and scalar-source interfaces. No standard complexity-class separation follows.

\section*{Declaration of generative AI and AI-assisted technologies in the manuscript preparation process}
During the preparation of this work, the author used ChatGPT (OpenAI) for copyediting, grammatical correction, and language polishing of the manuscript. The author reviewed and edited the resulting text as needed and takes full responsibility for the content of the article.

\end{document}